\pdfoutput=1
\documentclass[]{pasj02}
\usepackage{amsmath}
\usepackage{url}

\jyear{2026}
\Received{2026/09/15}
\Accepted{2026/12/12}

\graphicspath{{./}}

\begin{document}

\title{The carbon-rich fraction of Mira variables across the Galactic disk: a stellar-population perspective}

\author{
 Noriyuki \textsc{Matsunaga},\altaffilmark{1}\altemailmark
 \email{matsunaga@astron.s.u-tokyo.ac.jp}
 Arief \textsc{Ahmad},\altaffilmark{1,2}
}
\altaffiltext{1}{Department of Astronomy, Graduate School of Science, The University of Tokyo, 7-3-1 Hongo, Bunkyo-ku, Tokyo 113-0033, Japan}
\altaffiltext{2}{National Astronomical Observatory of Japan, 2-21-1 Osawa, Mitaka, Tokyo 181-8588, Japan}

\KeyWords{Galaxy: disk --- stars: AGB and post-AGB ---
stars: carbon --- stars: variables: other}

\maketitle

\begin{abstract}
The fraction of thermally pulsing asymptotic-giant-branch (TP-AGB) stars
that become carbon rich depends on the age and chemical composition
of their parent populations. We investigate this dependence across
the Galactic disk using Mira variables, large-amplitude pulsating stars
in late AGB evolution. We combine the all-sky Gaia DR3 long-period-variable sample
with C-rich/O-rich classifications and estimate individual distances from
chemistry-dependent infrared period--luminosity and period--luminosity--color
relations calibrated in the Large Magellanic Cloud.
The C-rich fraction, $f_{\rm C}=N_{\rm C}/(N_{\rm C}+N_{\rm O})$, increases
toward the outer disk and, at fixed radius, is generally lower away from
the Galactic plane. Effective vertical scale heights decrease toward
longer periods in both chemistry classes, demonstrating population stratification.
To interpret these trends, we consider two model-based descriptions
of the ranges of
stellar age and metallicity in which carbon stars are expected to form.
We express each as a carbon-star-producing (CSP) domain in age--metallicity space
and use independent Galactic stellar-population data that provide age and
elemental-abundance information to estimate the fraction of stars lying
within each domain. In 12 disk cells spanning $3\leq R_{\rm GC}<15$~kpc and
$|Z|<2$~kpc, the CSP population fraction traces the broad spatial variation
of the observed C-rich Mira fraction after fitting a common normalization
using the nine cells at $R_{\rm GC}\geq6$~kpc for each model,
although substantial inner-disk residuals remain.
Restricting the comparison to low-$\alpha$ populations improves the agreement,
but the inferred normalization remains sensitive to the adopted CSP domain
and uncertainty treatment.
Residuals of 0.17--0.28~dex in the fitted cells and larger inner-disk discrepancies,
together with assumptions and simplifications in the comparisons,
limit a quantitative test of TP-AGB evolution.
Nevertheless, this study demonstrates a framework for connecting
theoretical predictions of carbon-star formation and observed age--abundance
distributions with the C-rich/O-rich demographics of Mira variables
across the Galactic disk.
\end{abstract}

\section{Introduction}\label{sec:introduction}

The surface chemistry of a thermally pulsing asymptotic-giant-branch
(TP-AGB) star is determined by competition between the oxygen initially
present in its envelope and carbon transported to the surface by third
dredge-up events. Once the number ratio C/O exceeds unity, most oxygen is locked
in CO molecules and the atmosphere changes from O-rich to C-rich. The transition
depends on various factors: initial mass and chemical composition, mass loss, dredge-up
efficiency, and, at higher masses, hot-bottom burning
\citep{karakas2014,hoefner2018}.

Although this qualitative picture is well established, the mass, age, and
chemical-composition ranges that produce carbon stars remain uncertain
\citep{marigo1999,pastorelli2019,straniero2023}.
Third dredge-up efficiency depends strongly on the numerical treatment of convection
and convective-boundary mixing, whereas mass loss dictates the TP-AGB lifetime,
the total number of thermal pulses, and the rate of envelope depletion.
These processes are also
coupled through the strong changes in molecular opacity, pulsation, dust
formation, and wind properties that occur when C/O approaches and exceeds
unity (\cite{marigo2002}; Marigo et~al.\ \yearcite{marigo2013}, \yearcite{marigo2017}).
Consequently, different
TP-AGB models predict different carbon-star lifetimes and formation boundaries.
For example, Huscher, Finlator, and Jackiewicz (\yearcite{huscher2025}) found that a population synthesized from
their AGB models predicts a C-rich-to-O-rich AGB ratio in the Large
Magellanic Cloud (LMC)
about 1.7 times larger than observed, illustrating the remaining uncertainty
in the predicted efficiency of carbon-star formation.

In addition, the role of the initial abundance pattern follows directly from the
condition for carbon-star formation. Considering that oxygen is only weakly modified
during TP-AGB evolution, the carbon enrichment required to reach C/O $>1$ at the surface
is approximately
\begin{equation}
 \Delta n_{\rm C,crit}
 \simeq n_{\rm O,0}-n_{\rm C,0},
 \label{eq:critical_carbon}
\end{equation}
where $n_{\rm C,0}$ and $n_{\rm O,0}$ are the initial envelope abundances.
If initial oxygen abundance affects the transition to C-rich chemistry,
$[\mathrm{Fe/H}]$ alone need not be an adequate population coordinate.
At fixed $[\mathrm{Fe/H}]$, an oxygen-enhanced population starts
with a lower C/O ratio and requires more cumulative dredge-up to become C-rich.
In most TP-AGB calculations, this effect has been included only
indirectly through the adopted total metallicity and initial abundance
mixture \citep{marigo1999,marigo2017,karakas2014,
pastorelli2019,pastorelli2020}. Calculations that vary initial C/O or
$[\mathrm{O/Fe}]$ independently at fixed mass and iron abundance remain
limited. 

Observational constraints are likewise non-unique. Carbon-star luminosity
functions, C-rich-to-O-rich AGB number ratios, and AGB stars in clusters
have been used to calibrate dredge-up and mass-loss prescriptions
\citep{groenewegen1993,marigo1999,girardi2007}. More recently, 
Pastorelli et~al.\ (\yearcite{pastorelli2019}, \yearcite{pastorelli2020})
combined spatially resolved
star-formation and enrichment histories of the Small Magellanic Cloud (SMC)
and LMC with
population synthesis, calibrating TP-AGB models against
the observed numbers and luminosity functions of O-rich and C-rich AGB stars.
However, the observed number of carbon
stars also depends on the star-formation and enrichment histories, the
duration of the C-rich phase, circumstellar extinction, and classification
completeness.

Observations of nearby galaxies show a strong dependence of the
carbon-star fraction on metallicity, commonly parameterized by [Fe/H]
(Boyer et al.\ \yearcite{Boyer-2013}, \yearcite{Boyer-2019}). %
Population-synthesis calculations have also shown that carbon-star statistics
emerge from the combination of TP-AGB evolution with the star-formation
and chemical-enrichment histories of the parent population \citep{mouhcine2003}.
The decline of the carbon-star fraction at high metallicity is generally attributed to both changes in
TP-AGB evolution and the larger initial oxygen abundance that must be
overcome before C/O exceeds unity.
These integrated population constraints do not, however, uniquely separate the effects
of age and detailed chemical composition. The Milky Way provides a
complementary test because both quantities can be measured for large samples
of individual stars. Open-cluster studies already suggest a restricted
progenitor-age range: carbon-star formation occurs near
$M_{\rm i}\simeq1.8$--1.9\,$M_\odot$ (about 1.7--1.8~Gyr), while no carbon
stars were found among stars with initial masses below about 1.24\,$M_\odot$,
corresponding to ages older than approximately 4 Gyr
\citep{marigo2020,pal2021}. These constraints remain sparse, and neither a
universal upper metallicity limit nor a sharp old-age boundary is established.

Across the Galactic disk, the observed carbon-star fraction increases toward
larger radius and has commonly been linked to the radial metallicity gradient
\citep{lebertre2003,noguchi2004,ishihara2011}. Yet age, iron abundance, and
$\alpha$-element abundance vary together, and populations at the same
$[\mathrm{Fe/H}]$ can have different initial oxygen abundances. Mapping this
variation also requires reliable distances and a clean TP-AGB sample;
photometric carbon-star samples can include non-TP-AGB objects such as CH
stars and thereby bias inferred gradients.

Mira variables directly trace the late AGB, while their high luminosities and
large amplitudes make them discernible through much of the Galactic disk. Their
near-infrared period--luminosity relations provide a means to estimate distances
\citep{feast1989,whitelock2008,bhardwaj2025},
enabling us to map the Galactic distribution of C-rich and O-rich Miras.
Their pulsation periods also provide empirical
information on progenitor mass and population age. We use the C-rich
fraction
\begin{equation}
 f_{\rm C}\equiv \frac{N_{\rm C}}{N_{\rm C}+N_{\rm O}},
 \label{eq:fc}
\end{equation}
as the principal observable, where $N_{\rm C}$ and $N_{\rm O}$ are the numbers of C-rich and O-rich Miras.

Our first goal is to measure how $f_{\rm C}$ varies with Galactocentric
radius $R_{\rm GC}$ and height $|Z|$. Section~\ref{sec:Miras_in_galaxies}
constructs the Mira samples from Gaia DR3, infrared photometry, and the
C-rich/O-rich classifications of \citet{sanders2023}, and estimates their
distances. Section~\ref{sec:observational_trends} defines the Galactic-disk
sample, measures $f_{\rm C}$ in radial and vertical cells, and examines
the period dependence of the vertical structure.

Our second goal is to assess whether the age and chemical composition of
the parent populations explain this spatial variation. We use independent
APOGEE red-giant data \citep{majewski2017,abdurrouf2022,imig2023} as population
proxies, since direct abundance measurements of cool, pulsating,
molecule-rich Miras remain difficult \citep{lebzelter2014}.
Section~\ref{sec:disk_chemistry} defines two model-based carbon-star-producing
(CSP) domains in age--metallicity space, counts the APOGEE populations
within them, and compares their fractions with the Mira fractions in the
same spatial cells through a fitted common normalization. We also test
whether restricting the candidate populations to low-$\alpha$ stars
improves the correspondence. This comparison requires no individual Mira
ages or abundances. Section~\ref{sec:conclusions} summarizes the findings
and their limitations.

\section{Mira data and distance estimates}
\label{sec:Miras_in_galaxies}

In this section we describe the Mira samples, their chemistry classifications,
and the infrared photometry used to estimate distances.
We then validate the distance scale and present the Galactic sample and its spatial distribution.
Technical details of the photometric processing, calibration, distance
solver, validation tests, and released catalog are collected in
appendix~\ref{app:distance_calibration}.

\subsection{Mira samples, chemistry, and infrared photometry}
\label{subsec:mira_parent_samples}

The parent Galactic sample is drawn from the long-period-variable (LPV)
catalog in the third data release of the Gaia mission
(Gaia Collaboration \yearcite{gaia2016mission}, \yearcite{gaia2023dr3}).
Sanders and Matsunaga (\yearcite{sanders2023}), hereafter SM23, provide separate
surface-chemistry classifications for a high-amplitude LPV subset and for the
full Gaia DR3 LPV catalog. We select our Galactic Mira sample using the
following criteria:
\begin{itemize}
 \item An O-rich or C-rich label from the SM23 high-amplitude
 classification based on low-resolution Gaia BP/RP (XP) spectra
 (classification method \texttt{xpspectrum}).
 \item A period of $80\leq P\leq1000$~d and a relative formal
 frequency error below 0.1.
 \item A Gaia $G$-band Fourier semi-amplitude of
 $0.60\leq A_G<2.0$~mag for O-rich stars and
 $0.45\leq A_G<2.0$~mag for C-rich stars.
 \item 2MASS photometric quality flags A, B, or C in each of
 $J$, $H$, and $K_{\rm s}$ \citep{skrutskie2006}.
\end{itemize}
For a sensitivity test, we also consider a sample with a common
$0.50\leq A_G<2.0$~mag interval for both chemistry classes, retaining
all other parent-sample criteria. The public Galactic catalog contains
the union of the main and sensitivity samples after the distance-quality
requirements and satellite exclusions described below; flags identify
membership in each sample (see appendix~\ref{app:distance_catalog} for
catalog details).

We adopt the SM23 classification rather than the alternative period--mid-infrared
classification in \citet{iwanek2023}, because the SM23 scheme is tied to
spectroscopic (molecular) information in Gaia BP/RP spectra.
For C-rich stars, the XP-based selection corresponds to the SM23 Gold
sample. Our priority is purity of the chemistry classification:
misclassification of even a small fraction of the much more numerous O-rich
Miras could bias the C-rich fraction. We also tested a Gold+Silver
C-rich sample, adding photometrically classified objects without XP spectra
and with $p_{\rm C}>0.9$. This introduced an anomalously large faint
($G\gtrsim18$) component in low-latitude fields toward the inner Galaxy.
The excess among strongly reddened sources without XP spectra raises a
serious concern about contamination by misclassified O-rich stars. We
therefore exclude photometrically classified objects from the Galactic
analysis. 

\begin{figure}
 \begin{center}
  \includegraphics[width=0.98\columnwidth]{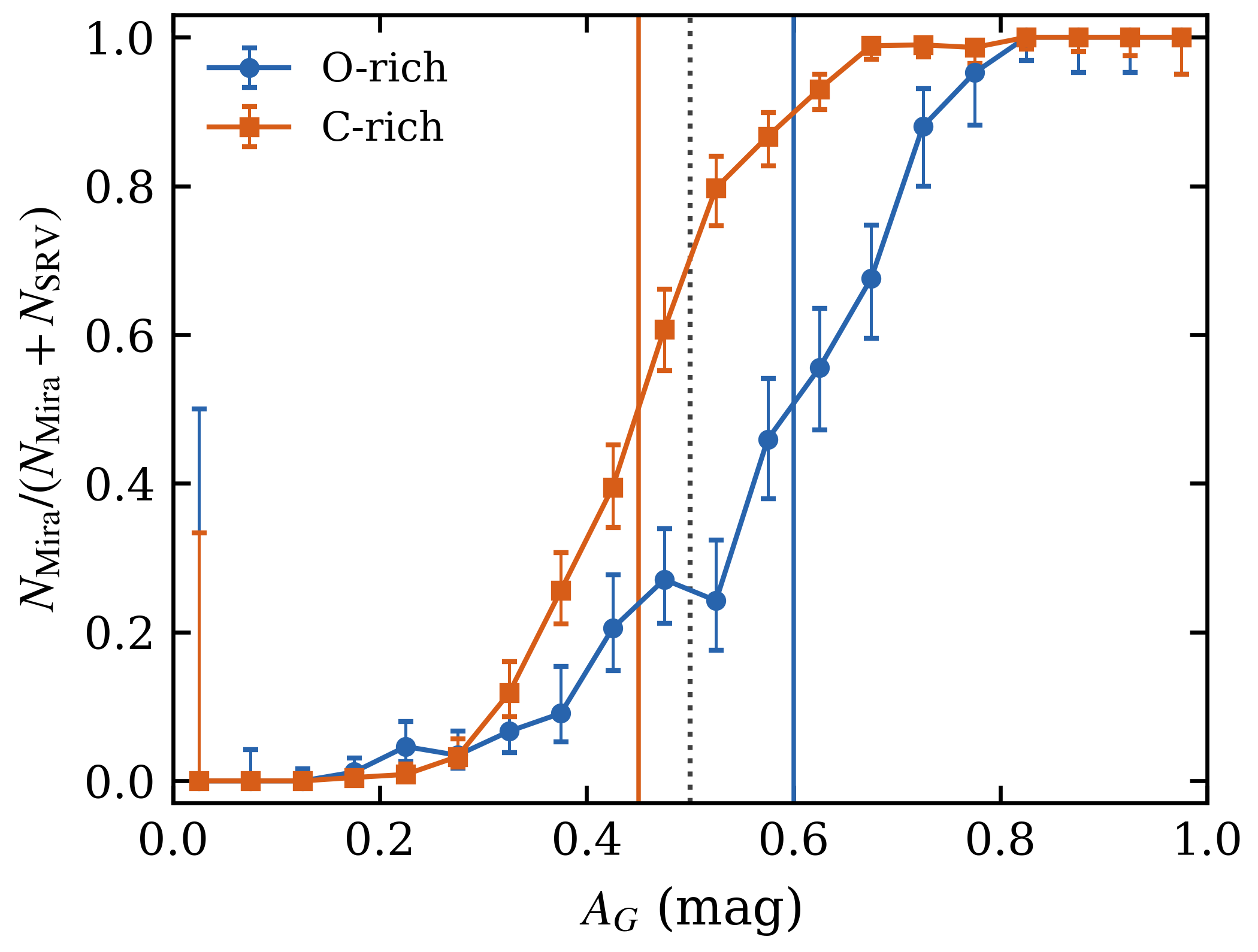}
 \end{center}
\caption{OGLE Mira fraction as a function of the Gaia Fourier
semi-amplitude $A_G$ for O-rich (blue circles) and C-rich (orange squares)
LPVs. The LMC+SMC sample has $150\leq P_{\rm OGLE}\leq600$~d and
$|P_{\rm Gaia}/P_{\rm OGLE}-1|\leq0.1$. Fractions are calculated in
0.05-mag bins with OGLE Miras and SRVs as the denominator; error bars
show 68\% Wilson intervals. Solid vertical lines mark the chemistry-specific
lower limits, and the dotted line marks the common 0.50-mag limit used
in the sensitivity test.
{Alt text: O-rich and C-rich Mira fractions increase with Gaia amplitude,
with the C-rich transition occurring at a lower amplitude. Colored solid
lines mark 0.60 and 0.45 mag, and a dotted line marks 0.50 mag.}}
\label{fig:mira_amplitude_fraction}
\end{figure}

Optical amplitudes depend on surface chemistry. Figure~\ref{fig:mira_amplitude_fraction}
shows the fraction of OGLE-classified Miras among matched Miras and
semiregular variables (SRVs) in the LMC and SMC as a function of $A_G$.
This fraction reaches 0.5 at approximately 0.60~mag for O-rich stars and
0.45~mag for C-rich stars, motivating our respective lower limits.
These are empirical criteria based on Gaia DR3, intended to select samples comparable to
the usual Mira classifications; they do not establish a universal boundary
or equal completeness for the two chemistry classes.
An alternative sample selection would use the sequences in the
period--luminosity plane to select sequence-C stars, including Miras.
However, sequence C also contains fundamental-mode SRVs, so this would
define a broader LPV population spanning a wider range of evolutionary stages.
We therefore retain the chemistry-dependent amplitude cuts
calibrated against OGLE Mira/SRV classifications to target Miras.

We also impose an upper limit of $A_G<2.0$~mag to exclude spuriously
large Fourier amplitudes, particularly near the known 190 and 380~d alias
periods \citep[appendix B]{sanders2023}. Among XP-classified sources satisfying
the period and frequency-error criteria, this cut removes 255 objects
(253 O-rich and 2 Gold C-rich), of which 187 lie
near these alias periods. Gaia epoch-photometry checks reveal substantial aliasing and phase-coverage
problems among these sources, so we conservatively exclude them from
the subsequent analyses.

For the Galactic Miras, we use single-epoch 2MASS $JHK_{\rm s}$ photometry
\citep{skrutskie2006} with quality flags A, B, or C in all three bands,
without individual pulsation-phase corrections.
In $W_1$ and $W_2$, we preferentially use mean magnitudes from
\textit{WISE}/NEOWISE time series \citep{wright2010,mainzer2014}, either
derived here or published by \citet{iwanek2023}. When a suitable time-series mean is
unavailable, we use an AllWISE profile-fit magnitude if it is a detection,
excluding upper limits. We correct it empirically to the mean-magnitude
system of \citet{iwanek2023} and include the correction scatter in its
uncertainty. Saturation and inadequate phase coverage can limit the
usable time-series photometry; our dedicated time-series analysis covers
only a subset of the Galactic sample.

For the LMC and SMC we adopt the Miras and their C-rich/O-rich classifications
given in the OGLE-III catalogs
(Soszy\'nski et al.\ \yearcite{soszynski2009}, \yearcite{soszynski2011}),
primarily because the SM23 high-amplitude classification is substantially
incomplete in the Clouds. SM23 labels are available for only
66.2\% of LMC Miras and 60.5\% of SMC Miras.
The incompleteness is particularly severe for optically faint C-rich Miras:
nearly half lack SM23 classifications. Adopting the OGLE classifications
avoids discarding this large, biased subset.
Where both schemes provide a label, they agree for 1,079 of 1,101 LMC Miras
(98.0\%) and 211 of 213 SMC Miras (99.1\%).

The LMC sample calibrates the distance relations, while the SMC provides an
external distance check; neither enters the Galactic-disk analysis.
For the LMC we convert single-epoch 2MASS $JHK_{\rm s}$ measurements to
intensity means using OGLE-based phase corrections; for the SMC check we
use near-infrared time-series means from the InfraRed Survey Facility
(IRSF; \cite{ita2021}).
Both Cloud samples also use WISE/NEOWISE $W_1$ and $W_2$ intensity means
that we derived from the time-series data over $\sim$10~yr.
Thus the main near-infrared difference from the Galactic sample is the use
of mean photometry, while the Galactic WISE inputs include published means
and corrected AllWISE measurements as described above.

\subsection{LMC PL and PLC relations}
\label{subsec:lmc_distance_calibration}

We use the 1,663 OGLE-III LMC Miras (469 O-rich and 1,194 C-rich;
\cite{soszynski2009}) to calibrate near- and mid-infrared period--luminosity
(PL) and period--luminosity--color (PLC) relations. We adopt the
LMC distance of 49.59~kpc, or $\mu_{\rm LMC}=18.477$~mag, determined from
detached eclipsing binaries (DEBs) by \citet{pietrzynski2019}.
The calibration uses this common distance without individual corrections
for LMC disk geometry or interstellar extinction.

O-rich Miras define relatively narrow PL sequences, which we describe by
quadratic functions of logarithmic period to include the long-period
curvature. C-rich Miras show wavelength-dependent departures from simple PL
sequences that correlate with color. Their PLC relations therefore include
band-dependent color terms to account empirically for circumstellar
reddening and emission. For target stars (mostly Galactic),
the PLC color is corrected for
foreground interstellar extinction and retains circumstellar effects.
The calibration approximates these colors by the LMC mean colors without
individual extinction corrections.
We use $J-H$ for the $H$-band relation and
$H-K_{\rm s}$ for the $K_{\rm s}$, $W_1$, and $W_2$ relations.

\subsection{Distance estimation for individual Miras}
\label{subsec:mw_distances}

We estimate individual distances by requiring consistency of the available
apparent moduli with the calibrated LMC relations. For O-rich Miras
we use every valid PL relation among $JHK_{\rm s}W_1W_2$ at all periods,
giving three to five bands per star. For C-rich Miras we use the
$H$- and $K_{\rm s}$-band PLC relations, which together require $JHK_{\rm s}$
photometry, and append the $W_1$ and $W_2$ PLC relations when available.

We jointly fit the distance modulus $\mu_0$ and extinction $A(K_{\rm s})$ using
\begin{equation}
 m_\lambda=M_\lambda(P,C)+\mu_0
 +R_\lambda A(K_{\rm s}),
 \label{eq:mw_distance_model}
\end{equation}
where $R_\lambda=A_\lambda/A(K_{\rm s})$ is the extinction ratio from the
mean infrared extinction law of \citet{xue2016}. The color terms $C$ are absent for
O-rich PL relations and included in C-rich PLC relations.
For an O-rich Mira, each band gives an implied distance modulus at each
trial $A(K_{\rm s})$. We determine the extinction and common modulus by
minimizing the covariance-weighted residuals among these estimates.
The C-rich fit follows the same logic, but at each trial extinction we also
deredden the colors before evaluating the PLC relations. Thus extinction
affects both the direct magnitude correction and the color-dependent
absolute magnitudes in the C-rich fit.

We require non-negative interstellar extinction. For C-rich Miras, the
dereddened $J-H$ and $H-K_{\rm s}$ colors must also be consistent, within
their uncertainties, with the LMC calibration ranges. Ambiguous solutions
or those failing the final distance and fit-quality criteria are rejected.

We propagate photometric measurement errors, period errors, and the
empirical residual covariance among the adopted relations into the
individual distance uncertainties. Galactic single-epoch 2MASS measurements are not phase-corrected.
We retain the PL/PLC coefficients calibrated with phase-corrected LMC
photometry, but use the residuals of uncorrected LMC measurements about
those fixed relations to describe the predictive scatter for Galactic
targets. This replaces the phase-corrected calibration scatter rather than
adding a second independent phase-error term. The 350-d division for
O-rich Miras changes the residual covariance and the additional
long-period model-scatter term, while all valid bands remain in the fit.
The resulting individual errors also enter
the subsequent Monte Carlo distance perturbations.

\subsection{Validation of the distance scale}
\label{subsec:distance_validation}

We first test internal consistency by applying the distance solver back to
the LMC, and use the SMC as an external test. Both checks use near-infrared
mean photometry and all accepted WISE time-series means, with the PL/PLC
coefficients held fixed. After correcting the individual moduli to the
LMC center using the adopted disk geometry \citep{pietrzynski2019,riess2019},
the weighted-mean offsets from 18.477~mag are $-0.014$~mag
for 425 O-rich Miras and $-0.035$~mag for 991 C-rich Miras.
The LMC comparison is a closure test using the calibration population.
For the 86 SMC Miras with IRSF mean magnitudes, the center-corrected weighted mean is
$18.933\pm0.028$~mag, an offset of $-0.044$~mag from the eclipsing-binary
modulus of 18.977~mag \citep{graczyk2020}. The chemistry-specific weighted
offsets are $-0.057$~mag for 72 C-rich and $-0.005$~mag for 14 O-rich Miras.
The Cloud geometry corrections are applied only after estimating the
individual distances; they do not enter the Galactic distance solver.

We also examine O-rich Miras toward the Galactic center as an independent
distance-scale check, retaining the SM23 O-rich labels without the XP requirement
and using the common $0.50\leq A_G<2.0$~mag amplitude selection.
Because the SM23
chemical classifications rely on optical Gaia data, the classified sample
is strongly limited by extinction. At sufficiently high extinction, Miras
behind the obscuring dust may be absent from the sample altogether.
Even at more moderate extinction, preferential loss of fainter, more distant
Miras can bias the observed distribution toward the near side of the bulge.
To reduce this selection bias, we use the two-dimensional extinction map
of \citet{surot2020} to select sightlines with $A(K_{\rm s})<0.3$~mag
within $|l|<10^\circ$ and $|b|<3^\circ$, and require each Mira's formal
distance-modulus uncertainty to satisfy $\sigma(\mu)<0.5$~mag.
The map supplies the sightline selection;
each Mira's extinction is still fitted from the PL relations.
Then, fits to the longitude-dependent distance-modulus modes within
$|l|<7.5^\circ$ give longitude-zero intercepts
of approximately 14.56 and 14.47~mag (8.16 and 7.82~kpc) for periods
$P<350$~d and $P\geq350$~d, respectively. Incompleteness and Galactic structure affect
these distributions, so this is a qualitative check of the distance scale
and does not determine $R_0$ or set the PL/PLC calibration.

Together, the SMC and Galactic-center comparisons support the distance scale
for C-rich Miras and for both short- and long-period O-rich Miras at
approximately the 0.05--0.15~mag level. The absolute mean Cloud offsets are below
0.06~mag, and both Galactic-center estimates agree with the adopted
$R_0=8.2$~kpc to within about 0.10~mag in distance modulus.
The tests nevertheless have limitations: the Cloud samples do not fully
test the transfer to Galactic populations and single-epoch near-infrared
photometry, while selection effects and Galactic structure affect the
Galactic-center comparison. We therefore retain 0.1--0.15~mag as a
conservative allowance for distance-scale systematics, rather than a
statistically determined upper bound. This common scale uncertainty is
distinct from the individual formal errors; it is not added to those errors or to
the Monte Carlo distance perturbations.

\subsection{Galactic sample and spatial distribution}
\label{subsec:mw_sample}

When constructing the non-satellite distance catalog, we exclude likely non-Galactic Miras toward
three satellite galaxies: the LMC, SMC, and Sagittarius dwarf spheroidal
galaxy (Sgr dSph).
We first flag objects at distances greater than 15~kpc that lie
within $8^\circ$ of the LMC center, $(\alpha,\delta)=(80.8939^\circ,-69.7561^\circ)$,
or within $5^\circ$ of the SMC center, $(\alpha,\delta)=(13.1867^\circ,-72.8286^\circ)$.
For Sgr dSph, we first select Miras within $5^\circ$ of
$(\alpha,\delta)=(283.8313^\circ,-30.5453^\circ)$
\citep{gaia2018kinematics} whose usable adopted PL/PLC distances satisfy
$20\leq d\leq35$~kpc.
We then require the Gaia DR3
proper-motion vector to lie within $1.5~{\rm mas\,yr^{-1}}$ of
$(\mu_{\alpha *},\mu_\delta)=(-2.695,-1.384)~{\rm mas\,yr^{-1}}$
\citep{goldstein2025}, i.e.,
$[(\mu_{\alpha *}+2.695)^2+(\mu_\delta+1.384)^2]^{1/2}<1.5$
when the proper motions are expressed in ${\rm mas\,yr^{-1}}$.
We also retain V1243 Sgr (Gaia DR3 6764153683916625408), which lacks
a proper-motion measurement. With the main amplitude selection, these
criteria identify 74 Miras (44 O-rich and 30 C-rich) as likely Sgr dSph
members. The separate Sgr period-distribution comparison retains the SM23
chemistry labels without requiring an XP classification.
These flags do not confirm the membership of individual Miras
in the satellite galaxies, but they provide a conservative exclusion
of likely satellite Miras from the Galactic-disk analysis.
The satellite membership lists are applied before constructing the public
Galactic catalog and are held fixed in the subsequent uncertainty resampling.

After the distance-quality requirements and these satellite exclusions,
the public Galactic catalog contains
59,527 Miras: 57,874 O-rich and 1,653 Gold C-rich objects.
This catalog contains the union of the main and common-0.50-mag amplitude
selections. The main selection contains 56,897 stars (55,244 O-rich and
1,653 C-rich); the sensitivity selection contains 59,406 stars.
All have usable adopted distances.
The Galactic-disk analysis applies additional geometric and kinematic
selections.

\begin{figure*}[!t]
 \begin{center}
  \includegraphics[width=0.90\textwidth]{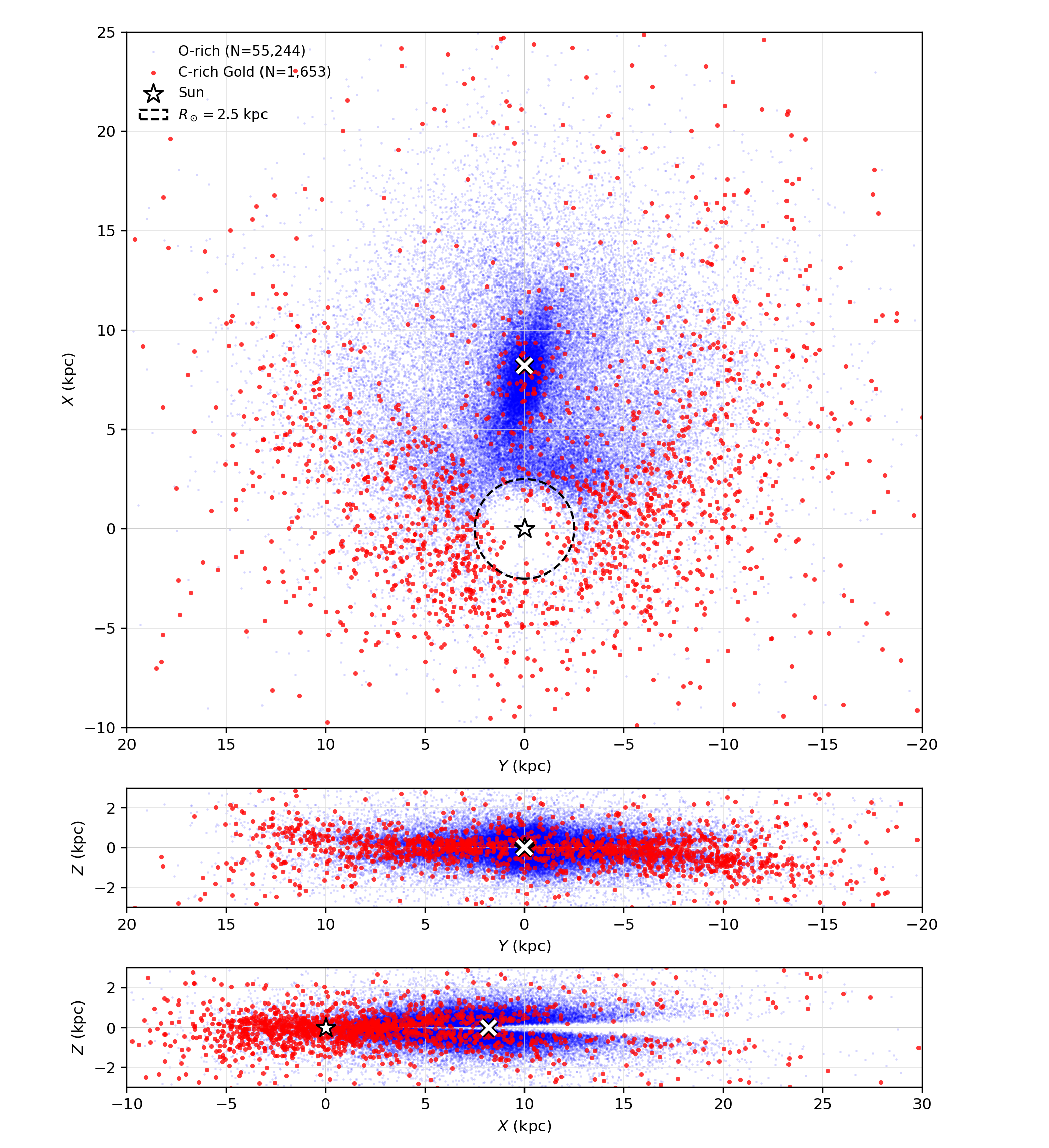}
 \end{center}
\caption{Sun-centered distribution of Galactic Miras with usable adopted distances,
after the main amplitude selection and before the disk-specific cuts.
C-rich Gold Miras are
shown in red and the XP-classified SM23 O-rich sample in blue. The upper panel
is the Galactic-plane projection; the middle and lower panels show the
vertical distribution. Coordinates are defined such that the Sun is at
$(X,Y,Z)=(0,0,0)$~kpc and the Galactic center at $(8.2,0,0)$~kpc. The white
star and white cross mark these positions, respectively. The black dashed
circle in the upper panel marks a heliocentric cylindrical radius of
2.5~kpc. Objects inside it remain visible here but are excluded from the
disk $f_{\rm C}$ analysis; no analogous local cut is applied to APOGEE.
{Alt text: Three Sun-centered Cartesian projections compare a large blue
O-rich Mira population with a sparser red C-rich Gold population.}}
\label{fig:gold_silver_distribution}
\end{figure*}

Figure~\ref{fig:gold_silver_distribution} shows the main amplitude-selected
Galactic sample with usable adopted distances after satellite exclusion but before the
disk-specific spatial and kinematic selections in the next section.
Its 1,653 C-rich Gold Miras provide a wide-area map of the Galactic
C-rich Mira distribution, subject to the optical and XP selection described
above. In contrast to
the strong rise in the O-rich Mira density toward the Galactic center, the
C-rich density changes only gradually from the central regions to the outer
disk. The bending and vertical broadening of the outer C-rich distribution
are consistent with the Galactic warp and flare. These
qualitative features are consistent with earlier large-scale Mira and carbon-star
maps \citep{iwanek2023,kushwahaa2026}.

\section{Observational trends of the C-rich Mira fraction in the Galactic disk}
\label{sec:observational_trends}

\subsection{Galactic-disk sample selection}
\label{subsec:mw_spatial_selection}

We compute Sun-centered Cartesian coordinates and Galactocentric cylindrical
coordinates with an adopted $R_0=8.2$~kpc. Throughout this paper,
$R_{\rm GC}$ denotes the Galactocentric cylindrical radius, measured from
the Galactic center to the star's projection onto the Galactic plane.
We first require a usable Mira distance with
$\sigma(\mu)<0.5$~mag. We then select $3\leq R_{\rm GC}<15$~kpc and
$|Z|<2$~kpc and exclude the heliocentric cylinder
$\sqrt{X^2+Y^2}<2.5$~kpc, where the observed Mira density indicates local
catalog incompleteness. This geometric stage contains 32,813 known-chemistry
Miras: 1,185 C-rich and 31,628 O-rich objects.

We next use transverse kinematics to exclude strongly disk-inconsistent
sources. We calculate
velocities from the Gaia proper motions and the adopted distances and compare
them with the prediction for a circular disk orbit. We adopt
$V_{\rm c}=232.8$ km s$^{-1}$ \citep{mcmillan2017} and the solar
Galactocentric cylindrical velocity
$(V_{R,\odot},V_{\phi,\odot},V_{Z,\odot})=(-12.9,245.6,7.78)$ km s$^{-1}$
\citep{drimmel2018}. We define $\Delta v_l$ and $\Delta v_b$ as the
observed transverse velocities minus these circular-orbit predictions.
Using 50 and 30~km~s$^{-1}$ as working velocity scales in longitude and
latitude, respectively, we define
\begin{equation}
 \rho_\perp=\left[\left(\frac{\Delta v_l}{50\ {\rm km\ s}^{-1}}\right)^2
 +\left(\frac{\Delta v_b}{30\ {\rm km\ s}^{-1}}\right)^2\right]^{1/2},
 \label{eq:transverse_disk_distance}
\end{equation}
and we exclude a source only when its central value has $\rho_\perp>3$. This
threshold is approximately the quadrature combination obtained when both
normalized velocity residuals equal two. No additional distance-precision or
proper-motion-significance cut enters this step: sources without a usable Gaia
proper motion are retained rather than being classified as non-disk. The cut
removes 1,586 objects (1,573 O-rich and 13 C-rich), leaving the adopted sample
of 31,227 Miras (30,055 O-rich and 1,172 C-rich) used consistently in
the subsequent spatial analysis.
This kinematic selection ($\rho_\perp > 3$) serves as a deterministic threshold
rather than a full probabilistic disk--halo classification; residual halo contamination 
may therefore persist among sources with uncertain or missing astrometry.
The adopted disk subset is recorded by \texttt{UseFC}=1 in the released
catalog (appendix~\ref{app:distance_catalog}).
Subsequent spatial and period analyses start from those entries,
except that the distance-error Monte Carlo also allows initially external
objects in the parent catalog to enter a cell.

As sensitivity checks, we repeat the coordinate calculations, kinematic
exclusion, and spatial-cell assignment at $R_0=7.9$ and 8.5~kpc, keeping
the heliocentric distances fixed. These offsets are sensitivity tests,
not a confidence interval inferred from the Mira sample. These choices
give 30,806 and 31,537 disk Miras, respectively, compared with 31,227 in
the adopted sample. The integrated $f_{\rm C}$ is 0.03814, 0.03753, and
0.03675 at 7.9, 8.2, and 8.5~kpc, respectively. Relative to the adopted
case, the largest absolute changes among the 12 cell fractions are 0.0100
and 0.0239 for the lower and upper offsets; the Spearman rank correlations
with the adopted fractions are 1.000 and 1.000, respectively.
For all three choices $f_{\rm C}$ rises through all four radial bins
in every $|Z|$ slice. Thus the outward rise does not depend on this choice
of $R_0$. The height trends discussed below refer to comparisons at fixed
radius; pooling different radial populations can change the height ordering.

\begin{figure}
 \begin{center}
  \includegraphics[width=0.98\columnwidth]{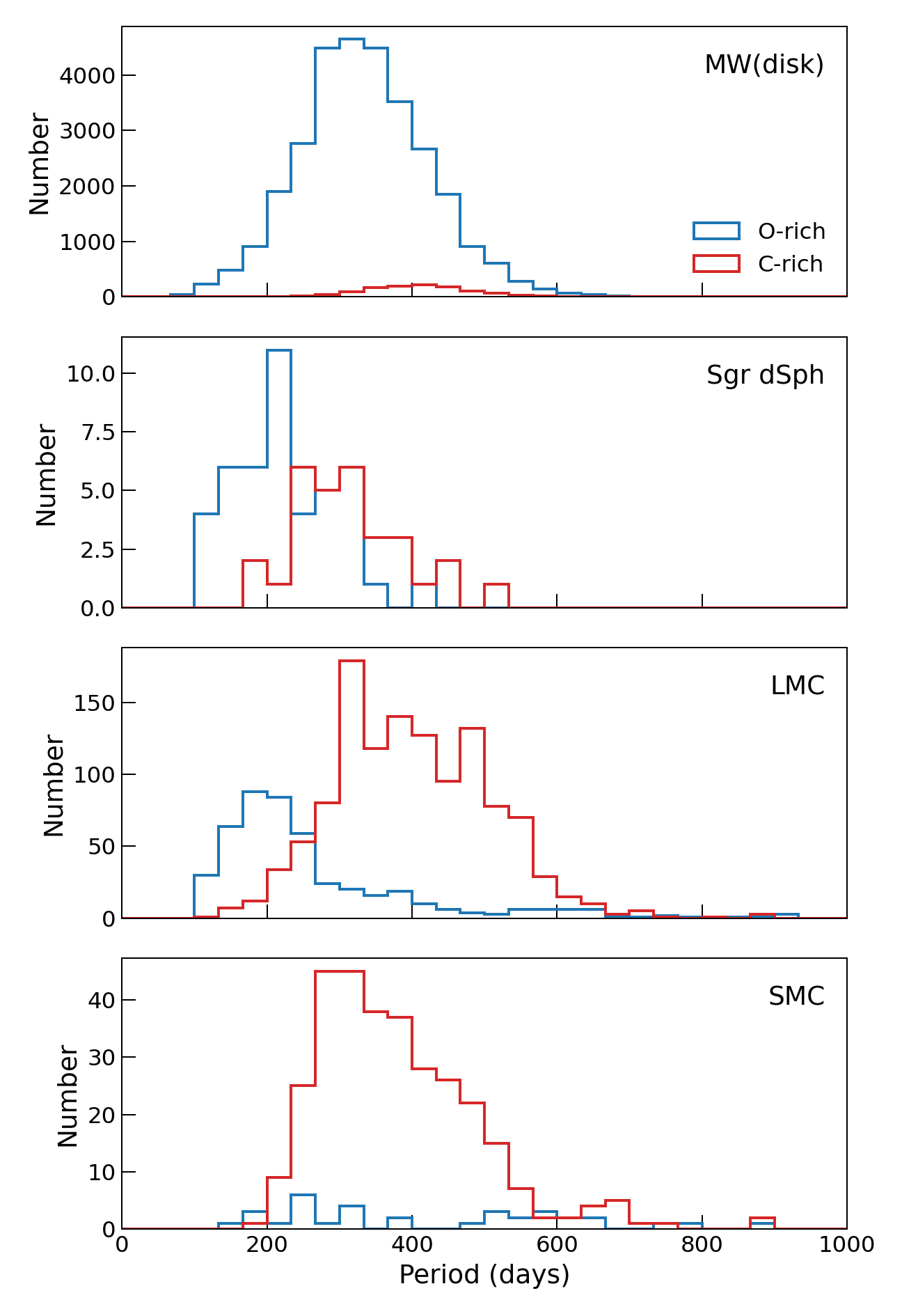}
 \end{center}
\caption{Global Mira period distributions separated by surface chemistry.
The Galactic disk panel uses the 31,227 Miras flagged \texttt{UseFC}=1.
The Sgr dSph panel uses the 74 likely members excluded using the position, distance,
and proper-motion criteria in subsection~\ref{subsec:mw_sample}, while the
Magellanic-Cloud panels use the OGLE samples. The vertical scales and survey selections differ.
{Alt text: Four histograms compare O-rich and C-rich Mira period counts in
the Galactic disk, Sgr dSph, LMC, and SMC.}}
\label{fig:period_hist}
\end{figure}

Figure~\ref{fig:period_hist} compares the chemistry-separated period
distributions of the Galactic disk, Sgr dSph, the LMC, and the SMC. 
The observed period distributions
show that C-rich Miras are far less numerous relative to O-rich Miras in the
Galactic disk than in any of the three satellites. Although the different
survey selection functions prevent a precise quantitative comparison, this
strong environmental contrast is consistent with the metallicity dependence
of carbon-star production found by
Boyer et al.\ (\yearcite{Boyer-2013}, \yearcite{Boyer-2019}).

\subsection{Radial and vertical fraction trends}
\label{subsec:mw_spatial_results}

\begin{figure}
 \begin{center}
  \includegraphics[width=0.98\columnwidth]{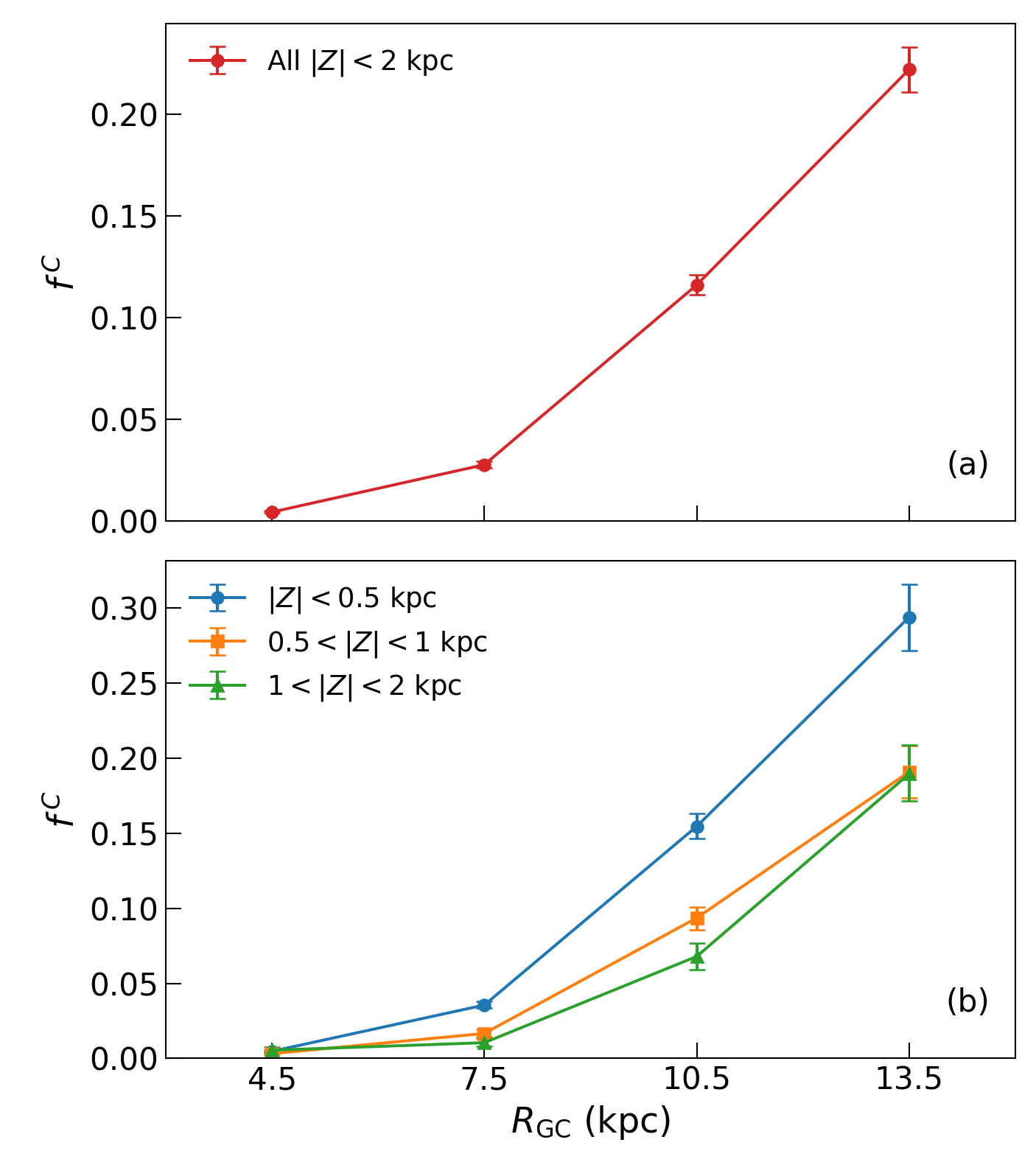}
 \end{center}
\caption{Radial C-rich Mira fraction from 10,000 catalog-bootstrap plus
distance-error realizations.  In each realization all distances are
perturbed and stars are reassigned to the spatial bins; the nominal
$\rho_\perp>3$ cut is held fixed for each object. The upper panel
integrates over $|Z|<2$~kpc; the lower panel separates the three adopted
height layers.  Points are the medians and error bars span the 16th--84th
percentiles.  The strong outer-disk rise remains after distance reassignment,
although migration has its largest effect in the 12--15~kpc bin.
{Alt text: Two radial profiles of the C-rich Mira fraction.  The upper panel
combines all heights below 2~kpc, while the lower panel shows three height
layers; all profiles rise strongly toward the outer disk.}}
\label{fig:fc_distance_bootstrap}
\end{figure}

Figure~\ref{fig:fc_distance_bootstrap} shows the radial trend of the C-rich Mira fraction $f_{\rm C}$.
These are observed fractions without a completeness correction.
No period cut is imposed beyond the base selection $80\leq P\leq1000$~d.
We estimate the regional fractions and their uncertainties from 10,000
Monte Carlo realizations that account for finite sample sizes and migration
across spatial boundaries.
We start from the main amplitude-selected subset of the published
non-satellite catalog and require $\sigma(\mu)<0.5$~mag, leaving 56,726
objects before spatial selection.
In each realization we resample this parent catalog with replacement,
draw an independent distance modulus
from the normal distribution $\mu'_j\sim {\cal N}(\mu_j,\sigma_{\mu,j}^2)$, recompute $R_{\rm GC}$ and $Z$,
and reapply the spatial, local-cylinder, radial-bin, and vertical-bin
selections. The nominal $\rho_\perp>3$ exclusion flag is carried with each
resampled object and held fixed; $\rho_\perp$ is not recalculated from the perturbed
distance. We then recalculate $f_{\rm C}$ in every cell. The median and 16th--84th
percentiles of these realizations define the quoted value and 68 per cent
interval.
The bootstrap parent catalog is not preselected in $R_{\rm GC}$ or $Z$.
We draw the combined C-rich and O-rich catalog without stratifying by
chemistry, while retaining each object's chemistry, sky position, and distance
uncertainty. The counts of both chemistry classes therefore fluctuate naturally in each
realization, while the associations between these properties are retained.
Only after perturbing the distances do we apply the spatial cuts, so the
calculation includes both stars leaving the analysis volume and stars whose
nominal positions lie outside it moving into the volume.
Throughout the analysis we use radial bins of 3--6, 6--9, 9--12, and 12--15~kpc and
vertical layers $|Z|<0.5$, $0.5\leq|Z|<1$, and $1\leq|Z|<2$~kpc.
These spatial cells correspond to figures~8 and 9 of \citet{imig2023},
who show the distribution of APOGEE red giants in the [Fe/H]--[Mg/Fe] plane.
The nominal adopted grid after the fixed $\rho_\perp>3$ cut contains 1,172
C-rich and 30,055 O-rich Miras, corresponding to $f_{\rm C}=0.0375$.
The distance-error Monte Carlo gives an integrated median of 3.673\%
(16th--84th percentiles: 3.568--3.780\%), compared with 3.266\%
(3.169--3.365\%) for the common-0.50-mag sensitivity sample.
The main sample includes more C-rich and fewer O-rich stars, but the
broad radial and vertical trends persist under both amplitude selections.

Table \ref{tab:regional_summary} lists the observed C-rich and O-rich Mira
counts at the nominal distances and the Monte Carlo median $f_{\rm C}$ in
all 12 radial--vertical cells.
It quantifies both trends visible in the lower panel of figure
\ref{fig:fc_distance_bootstrap}: at fixed height $f_{\rm C}$ rises outward,
while at fixed radius it generally declines away from the plane.  The APOGEE
population columns in the same table are introduced and interpreted in
section \ref{sec:disk_chemistry}.

\begin{table*}
 \tbl{Period-integrated Mira and candidate-population fractions by disk region.}{%
 \setlength{\tabcolsep}{2pt}
 \begin{tabular}{cccccccccc}
 \hline
 \multicolumn{2}{c}{Spatial cell} & \multicolumn{3}{c}{Miras} & \multicolumn{5}{c}{APOGEE population}\\
 \cline{1-2}\cline{3-5}\cline{6-10}
 $R_{\rm GC}$ & $|Z|$ & $N_{\rm C}$ & $N_{\rm O}$ & $f_{{\rm C},i}\pm\sigma_{\rm MC}$ &
 $N_{>0.5\,{\rm Gyr}}$ & $f_{{\rm A},i}\pm\sigma_{\rm MC}$ & $f_{{\rm A}\alpha,i}\pm\sigma_{\rm MC}$ &
 $f_{{\rm B},i}\pm\sigma_{\rm MC}$ & $f_{{\rm B}\alpha,i}\pm\sigma_{\rm MC}$\\
 (kpc)&(kpc)&&&&&&&&\\
 \hline
3--6&0--0.5&45&9850&$0.0047\pm0.0007$&2271&$0.0131\pm0.0024$&$0.0054\pm0.0015$&$0.0899\pm0.0059$&$0.0343\pm0.0037$\\
6--9&0--0.5&232&6288&$0.0356\pm0.0023$&3417&$0.0129\pm0.0019$&$0.0112\pm0.0018$&$0.1370\pm0.0057$&$0.1179\pm0.0054$\\
9--12&0--0.5&289&1568&$0.1546\pm0.0083$&8903&$0.0923\pm0.0030$&$0.0918\pm0.0030$&$0.4329\pm0.0051$&$0.4269\pm0.0051$\\
12--15&0--0.5&130&278&$0.2939\pm0.0220$&2424&$0.2162\pm0.0085$&$0.2160\pm0.0085$&$0.6680\pm0.0098$&$0.6644\pm0.0098$\\
\hline
3--6&0.5--1&11&3771&$0.0031\pm0.0009$&2841&$0.0265\pm0.0029$&$0.0093\pm0.0018$&$0.1548\pm0.0066$&$0.0326\pm0.0032$\\
6--9&0.5--1&43&2683&$0.0166\pm0.0025$&2903&$0.0178\pm0.0024$&$0.0133\pm0.0021$&$0.1410\pm0.0064$&$0.0918\pm0.0053$\\
9--12&0.5--1&145&1341&$0.0936\pm0.0076$&3939&$0.0790\pm0.0043$&$0.0778\pm0.0042$&$0.3669\pm0.0077$&$0.3533\pm0.0076$\\
12--15&0.5--1&112&360&$0.1908\pm0.0175$&1848&$0.1804\pm0.0091$&$0.1798\pm0.0091$&$0.6085\pm0.0114$&$0.6037\pm0.0115$\\
\hline
3--6&1--2&10&1658&$0.0055\pm0.0019$&2606&$0.0527\pm0.0044$&$0.0221\pm0.0028$&$0.2564\pm0.0086$&$0.0616\pm0.0047$\\
6--9&1--2&12&1237&$0.0105\pm0.0028$&2368&$0.0323\pm0.0037$&$0.0197\pm0.0028$&$0.2148\pm0.0086$&$0.0883\pm0.0058$\\
9--12&1--2&55&707&$0.0679\pm0.0087$&1924&$0.0752\pm0.0060$&$0.0682\pm0.0059$&$0.3603\pm0.0112$&$0.3106\pm0.0106$\\
12--15&1--2&88&314&$0.1895\pm0.0187$&1339&$0.1676\pm0.0104$&$0.1655\pm0.0104$&$0.5962\pm0.0132$&$0.5824\pm0.0135$\\
 \hline
\end{tabular}}\label{tab:regional_summary}
\begin{tabnote}
A and B denote the model-based and literature-based CSP domains,
respectively; an $\alpha$ suffix restricts the numerator to the adopted
low-$\alpha$ sequence. $N_{>0.5\,{\rm Gyr}}$ includes selected APOGEE stars
with $\log_{10}(t/{\rm yr})>8.699$. All four population fractions use this same
age-selected population as their denominator. Integer counts use nominal
positions and parameters, whereas the displayed fractions are medians of
10,000 catalog-resampling and measurement-error realizations and therefore
need not equal ratios of the displayed counts. We quote
$\sigma_{\rm MC}=(P_{84}-P_{16})/2$. The APOGEE realizations include
a 0.15-dex $\log_{10}(t/{\rm yr})$ uncertainty and perturbations of distance,
$[\mathrm{M/H}]$, $[\mathrm{Fe/H}]$, and $[\mathrm{Mg/Fe}]$. Only the Mira
counts exclude the heliocentric cylinder
$\sqrt{X^2+Y^2}<2.5$ kpc; no analogous local cut is applied to APOGEE.
\end{tabnote}
\end{table*}

In the innermost radial bin, however, the two layers above
$|Z|=0.5$~kpc are not monotonically ordered. %
The two cells contain only 11 and 10 C-rich Miras at the nominal distances, and the
difference in $f_{\rm C}$ is not statistically significant.
Where the fraction of C-rich Miras is so small,
even a rare contribution from binary evolution may be non-negligible;
we return to this possibility in subsection~\ref{subsec:csp_prediction}.

\begin{figure*}
 \begin{center}
  \includegraphics[width=0.78\textwidth]{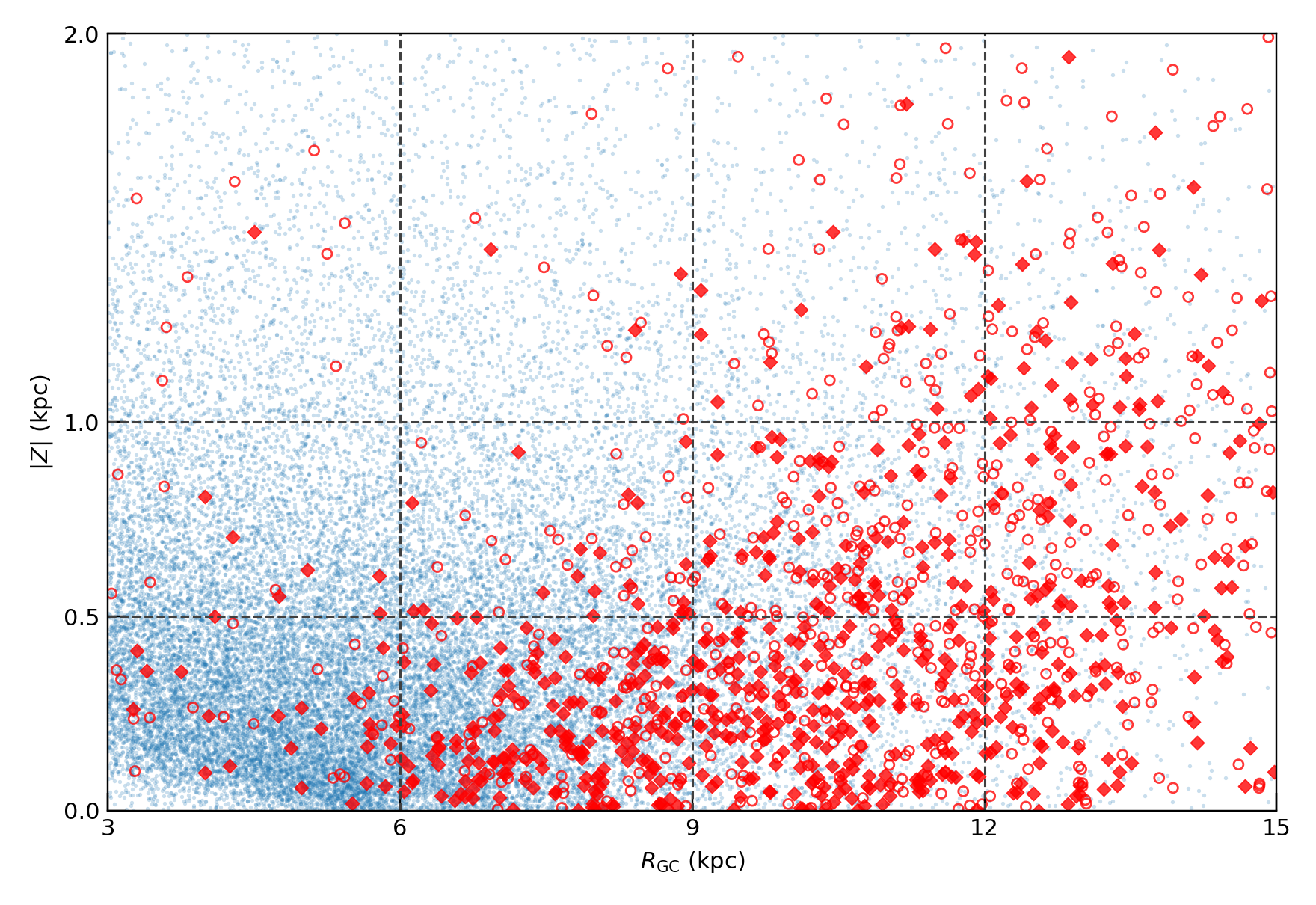}
 \end{center}
\caption{Distribution of the adopted Galactic-disk Miras in Galactocentric
radius and absolute height. Blue points show O-rich Miras. Open red circles
and filled red diamonds show C-rich Miras with $P<400$~d and $P\geq400$~d,
respectively. Dashed lines mark the radial and vertical boundaries used for
comparison with the Imig et al. regions. C-rich Miras are concentrated near
the plane at $R_{\rm GC}<9$~kpc but span a broader range of $|Z|$ farther
out, qualitatively consistent with the onset of outer-disk warp and flare.
{Alt text: Galactocentric radius versus absolute height for Galactic Miras.
Numerous blue O-rich sources form the background. Red C-rich sources cluster
near the plane inside 9~kpc and spread to greater heights at larger radii;
dashed lines divide the diagram into the Imig et al. spatial regions.}}
\label{fig:mw_rgc_absz}
\end{figure*}

Figure \ref{fig:mw_rgc_absz} shows the same sample in the
$R_{\rm GC}$--$|Z|$ plane. The C-rich Miras are strongly concentrated toward
the Galactic plane inside $R_{\rm GC}=9$~kpc. Beyond this radius, however,
they extend to substantially larger $|Z|$. This broadening is qualitatively
consistent with the Galactic warp and flare becoming important in the outer
disk \citep{iwanek2023,kushwahaa2026}, although this diagram alone cannot separate those structures from
population or selection effects. We therefore restrict the scale-height
analysis below to $3<R_{\rm GC}<9$~kpc. The relation between these spatial
trends and the age, metallicity, and $\alpha$-element composition of the disk
population is examined further in section \ref{sec:disk_chemistry}.

\subsection{Period-dependent vertical structure}
\label{subsec:mw_vertical_structure}

\begin{table}
\tbl{Effective vertical scale heights of C-rich and O-rich Miras.}{%
\begin{tabular}{lcccc}
\hline
Group & $R_{\rm GC}$ (kpc) & Period (d) & $N_{\rm fit}$ & $h_Z$ (kpc)\\
\hline
C-rich & $3<R_{\rm GC}<9$ & $P<400$ & 61 & $0.331^{+0.080}_{-0.059}$\\
C-rich & $3<R_{\rm GC}<9$ & $P\geq400$ & 100 & $0.206^{+0.026}_{-0.022}$\\
O-rich & $3<R_{\rm GC}<9$ & $100\leq P<300$ & 2486 & $0.657^{+0.040}_{-0.035}$\\
O-rich & $3<R_{\rm GC}<9$ & $300\leq P<400$ & 3332 & $0.336^{+0.009}_{-0.009}$\\
O-rich & $3<R_{\rm GC}<9$ & $400\leq P\leq600$ & 1490 & $0.214^{+0.007}_{-0.007}$\\
\hline
\end{tabular}}\label{tab:vertical_scale_heights}
\begin{tabnote}
$N_{\rm fit}$ is the number of stars at $0.2<|Z|<1$ kpc used in the
truncated-exponential likelihood. Uncertainties give the 16th--84th
percentiles of object bootstrap resampling.
\end{tabnote}
\end{table}

We also measure effective vertical scale heights for both C-rich and O-rich
Miras. We restrict this analysis to $3<R_{\rm GC}<9$~kpc. At larger radii,
the measured vertical distribution can be affected by the Galactic warp and
flare, making it difficult to distinguish a period--age effect from disk
structure or other selection effects. We start from the objects flagged \texttt{UseFC}=1 in the public catalog,
retain the disk selection, and additionally select $|Z|<1$~kpc and exclude the inner-Galaxy
sightlines with $|l|\leq30^\circ$, where extinction and crowding produce an
evident loss of objects close to the plane. We separate the C-rich sample at
$P=400$~d and divide the O-rich sample into 100--300, 300--400, and
400--600~d intervals. The 400-d division describes the C-rich vertical
structure. %
The selected sample contains 288 C-rich Miras and
11,260 O-rich Miras in the stated period intervals.

\begin{figure}
 \begin{center}
  \includegraphics[width=0.98\columnwidth]{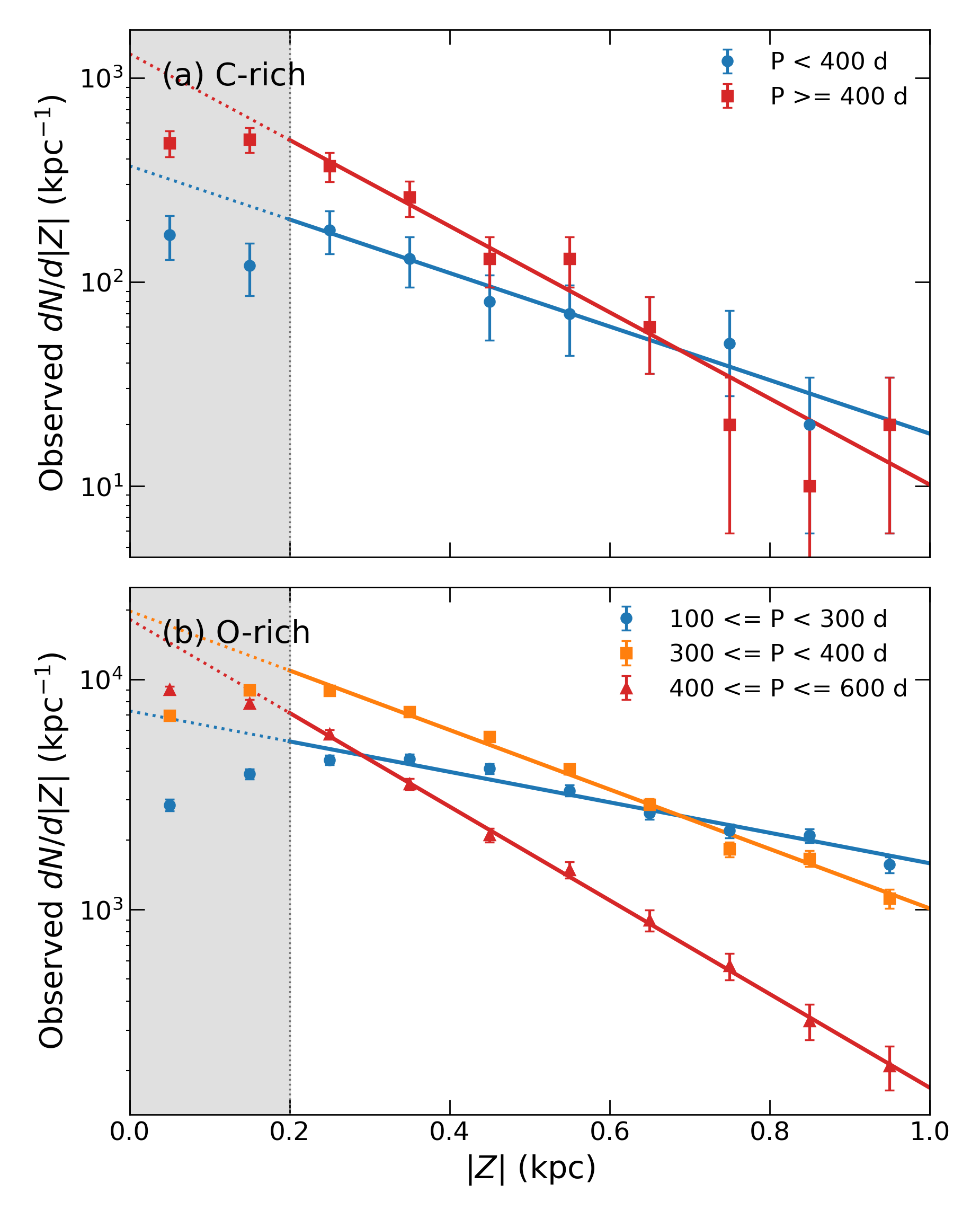}
 \end{center}
\caption{Vertical distributions and exponential fits for C-rich (upper) and
O-rich (lower) Miras in the period intervals indicated by the legends.
Both panels use $3<R_{\rm GC}<9$~kpc, $|l|>30^\circ$, and $|Z|<1$~kpc,
after applying the central $\rho_\perp>3$ cut. Solid lines show fits over
$0.2<|Z|<1$~kpc. The shaded region is excluded from the fits, and dotted
lines extrapolate the fits toward the plane. Error bars are Poisson
uncertainties. Numerical fit results are listed in
table \ref{tab:vertical_scale_heights}.
{Alt text: Two logarithmic vertical-density panels compare two C-rich and
three O-rich Mira period groups within 3--9~kpc of the Galactic center. In
both chemistry classes the fitted profiles become steeper toward longer
periods.}}
\label{fig:mira_scale_heights}
\end{figure}

The vertical distribution in each period group is approximately exponential
in $|Z|$, except for a deficit of objects near the plane, which is likely
due to interstellar extinction (figure \ref{fig:mira_scale_heights}).
To reduce the remaining near-plane incompleteness, we fit
$dN/d|Z|\propto\exp(-|Z|/h_Z)$ only over
$0.2<|Z|<1$~kpc, using the likelihood of an exponential distribution
truncated at both limits. Table \ref{tab:vertical_scale_heights} gives the
resulting maximum-likelihood scale heights and the 16th--84th percentiles
from 5,000 bootstrap realizations. In each realization we resample with
replacement the same number of stars within each chemistry and period group
over the fitted $|Z|$ range, and refit $h_Z$. Distances and period-group
membership are held at their catalog values in this bootstrap.
These bootstrap comparisons are conditional on the selected sample and
fixed catalog distances; they do not include random or systematic distance
errors or uncertainty in the selection function.
For both C-rich and O-rich Miras, the fitted scale height decreases across
the successive period groups. This trend is
consistent with longer-period Miras belonging, on average, to younger and
vertically thinner disk populations.
The C-rich $P<400$~d group has a scale height of 0.331~kpc, close to
0.336~kpc for O-rich Miras at 300--400~d; the long-period groups also have
similar values, 0.206 and 0.214~kpc. This supports period as a qualitative
age indicator with broadly comparable age scales for the two chemistries.
However, the period intervals differ: the C-rich short-period group
includes all $P<400$~d objects, and its long-period group is not restricted
to the O-rich 400--600~d interval. These comparisons therefore do not
establish quantitatively identical period--age relations. The
distribution-based comparison in appendix~\ref{app:period_age} also
suggests possible chemistry-dependent differences, although their size
is not independently calibrated.

Our long-period C-rich Mira scale height,
$h_Z=0.206^{+0.026}_{-0.022}$~kpc, agrees with the approximately 0.2~kpc
found for infrared-selected Galactic carbon stars
\citep{claussen1987,groenewegen1992} and
$0.180\pm0.020$~kpc for nearby N-, J-, and SC-type carbon stars
\citep{abia2020}.

The period dependence also agrees with earlier spatial and kinematic
evidence. Uttenthaler and Merchan-Benitez (\yearcite{uttenthaler2025})
found that the mean and upper envelope of $|Z|$ decrease with period in
Galactic Miras, and obtained a scale height of approximately 0.206~kpc
for their C-rich sample as a whole. Our period-resolved C-rich scale heights
provide a spatial counterpart to the lower velocity dispersions and younger
ages inferred for longer-period C-rich Miras by
Feast, Whitelock, and Menzies (\yearcite{feast2006}).

\section{Comparison with stellar populations in the Galactic disk}
\label{sec:disk_chemistry}

\subsection{APOGEE comparison sample}\label{subsec:apogee_sample}

Following the method described in \citet{imig2023}, we construct our Galactic-disk red-giant comparison sample directly from
the APOGEE DR17 allStarLite catalog \citep{majewski2017,abdurrouf2022}
from SDSS-IV \citep{blanton2017},
joined to version 1.6.1 of the DistMass value-added catalog
\citep{stonemartinez2024}. The abundances, their errors, and the survey-quality
information come from allStarLite; distances and ages come from DistMass.
The APOGEE data-reduction pipeline is described by \citet{nidever2015},
and the stellar parameters and abundances are determined with the APOGEE
Stellar Parameter and Chemical Abundances Pipeline
(ASPCAP; \cite{garciaperez2016}).
DistMass estimates distances and masses with neural networks using
spectroscopic effective temperature, surface gravity, metallicity, and carbon
and nitrogen abundances. The mass calibration uses asteroseismic masses for
evolved stars; ages are then inferred from the isochrone mass--age relation.
We adopt its corrected \texttt{AGE\_COR\_TW} estimates in the Imig-style
selection. These are model- and training-dependent ages, not direct age
measurements. The APOGEE RGB stars are not the direct precursors of the
Miras observed today, but they can represent the age and composition distribution
of the stellar populations in the same spatial regions.
Following the red-giant selection of \citet{imig2023}, 
we require a main-survey target
(\texttt{EXTRATARG}=0), signal-to-noise ratio $\geq50$,
$1\leq\log g\leq2$, and unset \texttt{STAR\_BAD} and \texttt{SN\_BAD}
flags. We additionally require a positive distance with relative
uncertainty $\leq20\%$, an age between 0.1 and 13.5 Gyr, and an unset DistMass
age-warning bit. Requiring finite essential inputs for the uncertainty
analysis gives a parent sample of 46,129 stars, of which 45,948 satisfy
$[\mathrm{M/H}]>-2$. Restricting these stars to the
$3\leq R_{\rm GC}<15$~kpc, $|Z|<2$~kpc grid leaves 36,783 stars. All are older
than 0.5~Gyr and form the nominal denominator of all APOGEE fractions
below. We do not apply the Mira sample's heliocentric-cylinder exclusion to
APOGEE. That exclusion addresses band-dependent saturation and chemistry-
dependent incompleteness among nearby bright Miras; we do not expect the same
effect to bias the APOGEE age--metallicity distribution.
We use the ASPCAP \texttt{M\_H} field as the metallicity indicator
and the \texttt{FE\_H} and \texttt{MG\_FE} fields for [Fe/H] and
[Mg/Fe], respectively. We use [Mg/Fe] below as our $\alpha$-abundance indicator.
For the low-$\alpha$ counts, [Fe/H] and [Mg/Fe] must be finite,
their measurement errors must be positive, and element bad-flag bits 0--6
must be unset; otherwise eligible stars remain in the population denominator. 

\subsection{CSP domains and population fractions}
\label{subsec:csp_domains}

\begin{figure}
 \begin{center}
  \includegraphics[width=0.98\columnwidth]{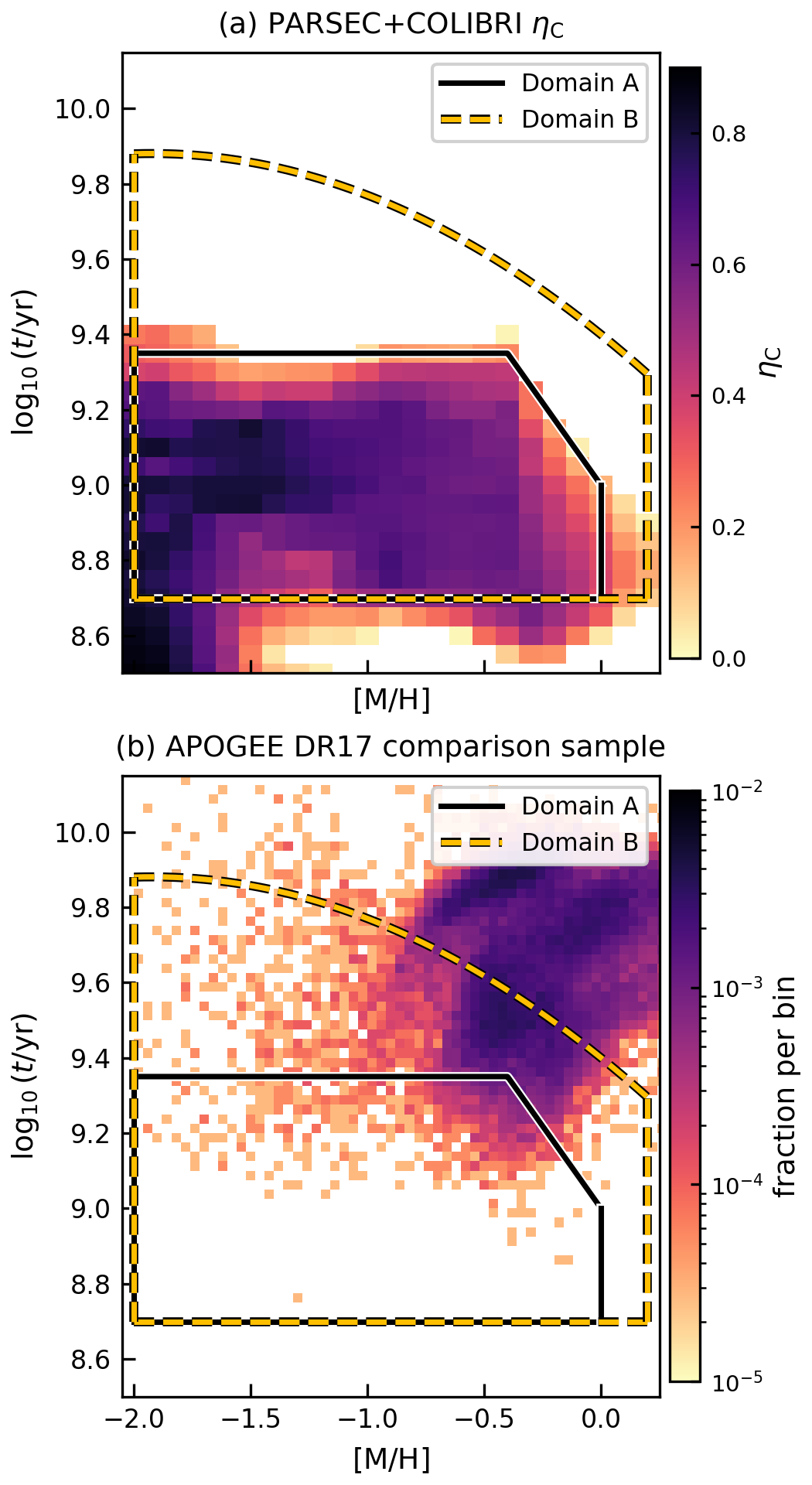}
 \end{center}
\caption{The two CSP-domain boundaries in age--metallicity space. The upper
panel shows the PARSEC+COLIBRI C-rich fraction among TP-AGB stars,
$\eta_{\rm C}$ from
equation~(\ref{eq:model_c_fraction}). For display, cells with
$\eta_{\rm C}\leq0.01$ and cells without TP-AGB model coverage
are white. The lower panel shows the normalized density of our quality-selected
APOGEE red giants in the common disk grid (subsection~\ref{subsec:apogee_sample}). Both panels use the
same reversed color map, with lower values shown in lighter colors; the
model fraction uses a linear scale and the stellar density uses a logarithmic
scale. Black solid and yellow dashed outlines show domain A
(equation~(\ref{eq:domain_a_selection})) and domain B
(equations~(\ref{eq:domain_b_boundary}) and (\ref{eq:domain_b_selection})),
respectively. Both domains use $\log_{10}(t/{\rm yr})=8.699$ as their lower
boundary. These domain outlines approximate continuous model predictions and
are not physical discontinuities.
{Alt text: Two vertically stacked metallicity--age maps show the model C-rich
TP-AGB fraction above and the observed APOGEE stellar density below. The same
compact solid domain-A outline and broader dashed domain-B outline are drawn
on both maps.}}
\label{fig:csp_domain_definitions}
\end{figure}

Figure~\ref{fig:csp_domain_definitions} compares the conditions for carbon-star
formation with the stellar populations observed in the Galactic disk.
The upper panel shows the predicted C-rich fraction among TP-AGB stars in
PARSEC+COLIBRI models, while the lower panel shows the age--metallicity
distribution of our APOGEE comparison sample
(subsection~\ref{subsec:apogee_sample}). Both panels use metallicity
$m\equiv[\mathrm{M/H}]$ and logarithmic age
$a\equiv\log_{10}(t/\mathrm{yr})$, where $t$ is the stellar-population age.
The overlaid boundaries mark two approximate carbon-star-producing (CSP)
domains, A and B, defined below.

In the single-star interpretation, Galactic-disk carbon stars are expected
to arise from the overlap between the age--metallicity range that permits
C-rich TP-AGB evolution and the populations actually present in the disk,
as traced here by APOGEE. The upper panel alone identifies where carbon
stars can form in the models; the lower panel shows how strongly the
observed populations occupy those conditions. It is this overlap that
provides a population-based predictor of the C-rich Mira fraction.

To construct the model map, we generated a grid of 782 PARSEC+COLIBRI isochrones using the Padova \texttt{CMD} interface
\citep{marigo2017}, spanning metallicities $-2.0\leq m\leq 0.2$ in steps of 0.1 dex and ages
$8.50\le a\le10.15$ in steps of 0.05~dex.
The adopted stellar-occupation weights assume the canonical two-part power-law
initial-mass-function (IMF) corrected for unresolved binaries
(Kroupa \yearcite{kroupa2001}, \yearcite{kroupa2002}). %
For each isochrone, TP-AGB points are identified using the \texttt{CMD} evolutionary-stage flag (\texttt{label = 8}), and carbon-rich models are identified when their surface abundance ratio satisfies C/O \(>1\). The \texttt{CMD} output provides \texttt{int\_IMF}, the cumulative integral of the adopted IMF along an isochrone. We therefore assign the interval between consecutive isochrone points \(j\) and \(j+1\) the occupation weight $w_j={\tt int\_IMF}_{j+1}-{\tt int\_IMF}_j$.
For the fiducial calculation, continuous quantities such as C/O are represented by their midpoint value across each interval, and an interval is assigned to the TP-AGB only when both bounding points are identified as being in the TP-AGB phase. The isochrone-weighted carbon-rich TP-AGB fraction is then
\begin{equation}
 \eta_{\rm C}(t,m)=
 \frac{\sum_{j\in{\rm TP-AGB}}w_j
  {\cal I}[(\mathrm{C/O})_j>1]}
 {\sum_{j\in{\rm TP-AGB}}w_j},
 \label{eq:model_c_fraction}
\end{equation}
where ${\cal I}$ is one when the midpoint surface C/O exceeds one and zero otherwise. Thus, $\eta_C$ is the C-rich fraction among TP-AGB stars in a single-age, single-metallicity population. It should not be interpreted as the fraction of the TP-AGB lifetime spent in the C-rich phase by an individual evolutionary track.
Age-metallicity cells without valid TP-AGB coverage are left undefined rather than assigned $\eta_C=0$. Within the model-covered region, carbon-rich production is concentrated mainly at intermediate ages and becomes progressively less efficient toward older ages and higher metallicity. The adopted \texttt{CMD} configuration uses PARSEC v1.2S together with the default COLIBRI TP-AGB prescription; the S\_35 and S\_37 components of this model family were calibrated against resolved AGB populations in the Magellanic Clouds
(Pastorelli et al.\ \yearcite{pastorelli2019}, \yearcite{pastorelli2020}).
As numerical checks, we repeated the calculation by assigning each IMF interval according to its left or right endpoint rather than its midpoint and by varying the carbon-rich criterion over C/O$=0.95$--1.05. These choices do not alter the broad morphology of the C-rich region.

The values of $\eta_{\rm C}$ identify where the stellar-evolution calculation
supports carbon-star production, but we do not assign those values to
individual APOGEE stars as continuous weights.
Instead, we use the morphology of the $\eta_C$ grid
to define a simple binary population-selection range,
hereinafter referred to as domain A. 
Adopting an age floor of $a_{\min}\equiv\log_{10}(0.5\,{\rm Gyr}/{\rm yr})=8.699$, 
we approximate the model-supported range above this floor by
a simple piecewise envelope.
Its zero--one indicator function equals one, $S_{\rm A}(a,m)=1$, when
\begin{equation}
 \begin{cases}
  -2<m<-0.4, & a_{\min}<a<9.35,\\
  -0.4\leq m\leq0, & a_{\min}<a<9-0.875m,
 \end{cases}
 \label{eq:domain_a_selection}
\end{equation}
and is zero otherwise.
This zero--one selection is a
population-counting device and does not imply that every selected star becomes
a C-rich Mira.
The envelope was set approximately by visual inspection of the $\eta_C$
model grid, without reference to the observed Mira fractions. Boundary
uncertainty is not included in the quoted statistical intervals.

We restrict the population comparison to ages above 0.5~Gyr for two reasons.
First, the APOGEE selection
used here targets red-giant-branch stars and therefore does not efficiently
trace younger stellar populations. Second, Miras younger than approximately
0.5~Gyr are expected to lie predominantly at
very long periods, $P\gtrsim700$~d,
for both chemistry classes, consistent with the general period--age trend 
\citep{feast2006,zhang2023}.
Miras in this long-period range constitute less than 1\% of our Galactic-disk sample.

To test sensitivity to the adopted age--metallicity range, we also use the
broader CSP domain indicated in figure~8 of \citet{Boyer-2013}.
That result is based on stellar-evolution models from \citet{marigo2013}
and represents one of several related C/M calculations.
We call this comparison selection domain B and approximate its upper age locus as
\begin{equation}
 a_{\rm B,max}(m)=9.4-0.5m-0.13m^2,
 \label{eq:domain_b_boundary}
\end{equation}
and set $S_{\rm B}(a,m)=1$ when
\begin{equation}
 -2<m\leq+0.2,\qquad a_{\min}<a<a_{\rm B,max}(m),
 \label{eq:domain_b_selection}
\end{equation}
with zero otherwise. The solid black and dashed yellow outlines in
figure~\ref{fig:csp_domain_definitions} show domains A and B, respectively.
Domain A selects a relatively young part of the observed APOGEE
distribution. Domain B admits a much broader age interval, especially at
low metallicity, and extends to a higher metal-rich cutoff. It therefore
also includes older populations that occupy a more densely populated part
of the APOGEE age--metallicity distribution.

For domain $q\in\{\mathrm{A,B}\}$ and spatial cell $i$, we define the
population fraction used to predict the Mira fraction as
\begin{equation}
 f_{q,i}=
 \frac{N_i(S_q=1,\ a>a_{\min})}{N_i(a>a_{\min})}.
 \label{eq:domain_fraction}
\end{equation}
We impose $[\mathrm{M/H}]>-2$ before calculating both counts.
These fractions describe membership in a potential
carbon-star-producing population; their conversion into predicted
C-rich Mira fractions requires additional assumptions about
evolutionary weighting and survey selection.

We also calculate the fraction restricted to the low-$\alpha$ population.
We use $[\mathrm{Mg/Fe}]$ (\texttt{MG\_FE}), rather than \texttt{O\_FE}
or the composite \texttt{ALPHA\_M}, as our $\alpha$-abundance indicator.
APOGEE oxygen abundances are determined from OH 
vibration--rotation lines and are sensitive to effective temperature and carbon
abundance through molecular equilibrium, with additional systematics in the
coolest giants \citep{jonsson2020,smith2021}.
Mg abundances, measured from several strong Mg\,\emissiontype{I} atomic lines, are among
APOGEE's most reliable $\alpha$-element measurements, making Mg a practical tracer
across our RGB sample \citep{jonsson2020}.
Following \citet{imig2023}, we define the low-/high-$\alpha$ separator by
\begin{equation}
 [\mathrm{Mg/Fe}]_{\rm sep} =
 \begin{cases}
  0.15-0.13[\mathrm{Fe/H}], & [\mathrm{Fe/H}]\leq0,\\
  0.15, & [\mathrm{Fe/H}]>0,
 \end{cases}
 \label{eq:alpha_boundary}
\end{equation}
classify stars with $[\mathrm{Mg/Fe}]<[\mathrm{Mg/Fe}]_{\rm sep}$ as
low-$\alpha$, and define
\begin{equation}
 f_{q\alpha,i}=
 \frac{N_i(S_q=1,\ \hbox{low-}\alpha,\ a>a_{\min})}{N_i(a>a_{\min})},
 \qquad q\in\{\mathrm{A,B}\}.
 \label{eq:domain_low_alpha_fraction}
\end{equation}
Thus $f_{{\rm A}\alpha,i}$ and $f_{{\rm B}\alpha,i}$ are the fractions of
all selected APOGEE stars older than 0.5~Gyr that are both inside the respective domain
and low-$\alpha$; they are not fractions conditional on being low-$\alpha$.
The low-$\alpha$ restriction is applied only to the APOGEE population and does not represent a separate PARSEC+COLIBRI calculation in which [O/Fe] or the initial C/O ratio is varied at fixed metallicity.
We denote the population fractions for domains A and B by $f_{{\rm A},i}$
and $f_{{\rm B},i}$, and their low-$\alpha$ subsets by
$f_{{\rm A}\alpha,i}$ and $f_{{\rm B}\alpha,i}$, respectively. The index
$i$, appended after a comma, identifies a spatial cell, as in
$f_{{\rm C},i}$; omitting it denotes the fraction over the full comparison
grid.

Interpreting $f_{q,i}$ or $f_{q\alpha,i}$ as a predictor of
$f_{{\rm C},i}$ requires explicit evolutionary assumptions.
Because the Mira phase is brief relative to the star's overall evolutionary lifetime,
we assume to first order that the surface chemistry observed during this phase
reflects whether the star became carbon rich through sufficient third dredge-up.
Cluster AGB stars support the possibility that
C/O$>1$ is reached before the Mira phase \citep{lebzelter2007,lebzelter2008},
whereas rare Miras that have changed toward C-rich spectra show that the
correspondence is not exact \citep{uttenthaler2011,uttenthaler2016}.
We therefore treat the correspondence between CSP-domain membership and
Mira chemistry as an approximation.
The full conversion would, however, require a more detailed understanding of
the underlying physics, including evolutionary flux, the probability of entering
the Mira phase, chemistry-dependent residence times, and survey selection.

Figure~\ref{fig:csp_domain_definitions} therefore illustrates why the
predicted carbon-star fraction depends on both the adopted CSP domain
and its overlap with the observed stellar populations. With the same APOGEE
denominator, the broader domain B includes more stars than domain A and
yields larger CSP population fractions. For a fixed conversion from these
population fractions to the C-rich Mira fraction, domain B would thus
predict a larger C-rich fraction; allowing the normalization to be fitted
instead makes that normalization depend on the adopted domain
(subsection~\ref{subsec:csp_prediction}). Because the age and metallicity
limits of carbon-star evolution remain uncertain, neither domain is an
established physical boundary. We therefore carry both domains through the
following analysis as a sensitivity test of how the assumed carbon-star
production range affects the inferred Mira fractions and their spatial
variation.

\subsection{CSP prediction of the C-rich Mira fraction}
\label{subsec:csp_prediction}

We compare the APOGEE population fractions in domains A and B and their
low-$\alpha$ subsets with the observed Mira fractions. For each population
proxy, we determine a single proportionality constant from the nine cells
at $6\leq R_{\rm GC}<15$~kpc and apply it to all 12 spatial cells.
The three cells at $3\leq R_{\rm GC}<6$~kpc, where relative sampling is
more uncertain, are excluded from the fit and retained for comparison:
\begin{align}
 \hat f_{{\rm C},i}({\rm A})
  &=K_{\rm A}f_{{\rm A},i},
  \label{eq:proportional_model_A}
  \\
 \hat f_{{\rm C},i}({\rm A}\alpha)
  &=K_{{\rm A}\alpha}f_{{\rm A}\alpha,i},
  \label{eq:proportional_model_Aalpha}
  \\
 \hat f_{{\rm C},i}({\rm B})
  &=K_{\rm B}f_{{\rm B},i},
  \label{eq:proportional_model_B}
  \\
 \hat f_{{\rm C},i}({\rm B}\alpha)
  &=K_{{\rm B}\alpha}f_{{\rm B}\alpha,i}.
  \label{eq:proportional_model_Balpha}
\end{align}
All four relations pass through the origin. We use the observed APOGEE
age--composition distributions as proxies for the Mira progenitor populations.
The normalizations may absorb common effects of the probabilities of entering
the Mira and C-rich phases, their residence times, and relative survey selection.
A single normalization cannot correct selection effects that vary among cells.
In particular, C-rich Miras can be fainter in Gaia $G$ than O-rich
Miras at comparable luminosity and distance, partly because of circumstellar
extinction. The optical detection and XP-classification limits may therefore
preferentially remove C-rich stars and lower $f_{\rm C}$ at large distances
or high extinction. Indeed, within the same radial annuli at $|Z|<0.5$~kpc,
changing the heliocentric distance limit can change $f_{\rm C}$ by roughly
10--30\% in relative terms (appendix~\ref{app:relative_completeness}).
This suggests a possible selection bias, but does not measure a completeness
correction because the sampled populations also change with distance.

For a predictor $p\in\{{\rm A},{\rm A}\alpha,{\rm B},{\rm B}\alpha\}$, we
fit in logarithmic space with equal weight for each of the
$N_{\rm fit}=9$ outer cells, denoted by $\mathcal{F}$. The least-squares normalization is therefore
\begin{equation}
 \log_{10}K_p=\frac{1}{N_{\rm fit}}\sum_{i\in\mathcal{F}}
 \log_{10}\!\left(\frac{f_{{\rm C},i}}{f_{p,i}}\right),
 \label{eq:equal_cell_normalization}
\end{equation}
so $K_p$ is the geometric mean of the nine fitted cell-wise ratios.
We measure the mismatch by the RMS of
$\log_{10}[f_{{\rm C},i}/\hat f_{{\rm C},i}(p)]$ across the same nine cells.
Residuals in the inner three cells are evaluated separately.

We propagate APOGEE sampling and measurement uncertainties with 10,000 Monte
Carlo realizations. Each realization resamples with replacement the
quality-selected parent catalog (subsection~\ref{subsec:apogee_sample})
before the metallicity and spatial cuts. It perturbs logarithmic age by the
representative 0.15-dex uncertainty of \citet{imig2023}, and perturbs distance,
$[\mathrm{M/H}]$, $[\mathrm{Fe/H}]$, and $[\mathrm{Mg/Fe}]$ by their reported
errors. We then recompute Galactic positions and reapply the spatial, age,
metallicity, CSP-domain, and low-$\alpha$ selections. Stars can therefore
move into or out of both a spatial cell and a CSP domain. Abundance errors
are treated as independent because their covariances are unavailable. All
four population proxies are evaluated within the same realization.
In each joint realization, we combine these APOGEE fractions with independently
resampled Mira fractions (subsection~\ref{subsec:mw_spatial_results}), refit
$K_p$, and compute the RMS over the nine fitted cells. All 10,000
realizations have positive fractions in these cells and enter the fits.
Two realizations have zero C-rich counts in an inner comparison cell;
these remain in the fraction and normalization calculations but are omitted
only from that cell's logarithmic-residual summary. Table~\ref{tab:regional_summary} lists the
resulting population fractions alongside the regional star counts and Mira
fractions.

\begin{figure*}
 \begin{center}
  \includegraphics[width=0.98\textwidth]{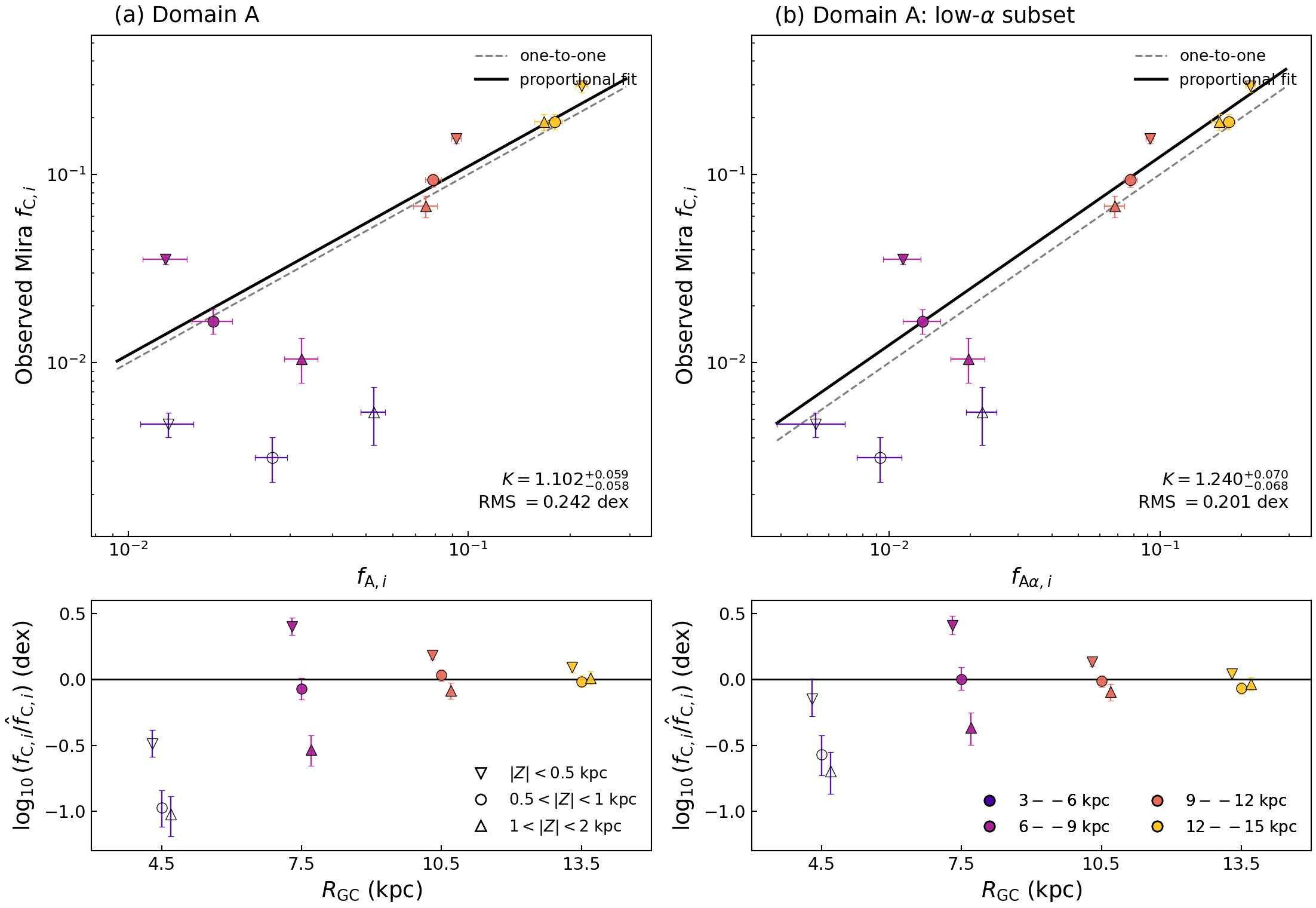}
 \end{center}
\caption{Observed period-integrated Mira $f_{{\rm C},i}$ compared with
$f_{{\rm A},i}$ (left) and $f_{{\rm A}\alpha,i}$ (right). The upper panels
show the proportional relations in equations~(\ref{eq:proportional_model_A}) and
(\ref{eq:proportional_model_Aalpha}) on logarithmic axes. Solid black
and dashed gray lines are the fitted and one-to-one relations. Markers and
error bars show the medians and 16th--84th percentiles of 10,000 joint catalog-resampling
and measurement-error realizations. Filled markers denote the nine fitted
cells at $R_{\rm GC}\geq6$~kpc; open markers denote the three inner cells,
which do not determine the fitted line or RMS. Inner-cell logarithmic
residuals use only realizations with positive C-rich counts. The lower panels show logarithmic residuals
against Galactocentric radius. Colors identify radial bins; downward
triangles, circles, and upward triangles denote $|Z|<0.5$,
$0.5\leq|Z|<1$, and $1\leq|Z|<2$~kpc, respectively. Counting only the low-$\alpha$
subset of domain A reduces the RMS, but
the largest remaining residuals are in the inner Galaxy.
{Alt text: Two log-log panels and two residual panels compare the observed
C-rich Mira fraction with the PARSEC+COLIBRI domain fraction before and after
a low-alpha restriction. The low-alpha relation has smaller scatter, while inner-Galaxy cells remain the
largest outliers.}}
\label{fig:a_alpha_prediction}
\end{figure*}

Domain A reproduces the broad spatial ordering of the observed Mira
fractions (figure~\ref{fig:a_alpha_prediction}). Restricting the population
to low-$\alpha$ stars reduces the RMS with or without resampling.
Substantial inner-Galaxy mismatches remain:
the fractions in the innermost radial bin are overpredicted, particularly
in the two layers above $|Z|=0.5$~kpc.

\begin{figure*}
 \begin{center}
  \includegraphics[width=0.98\textwidth]{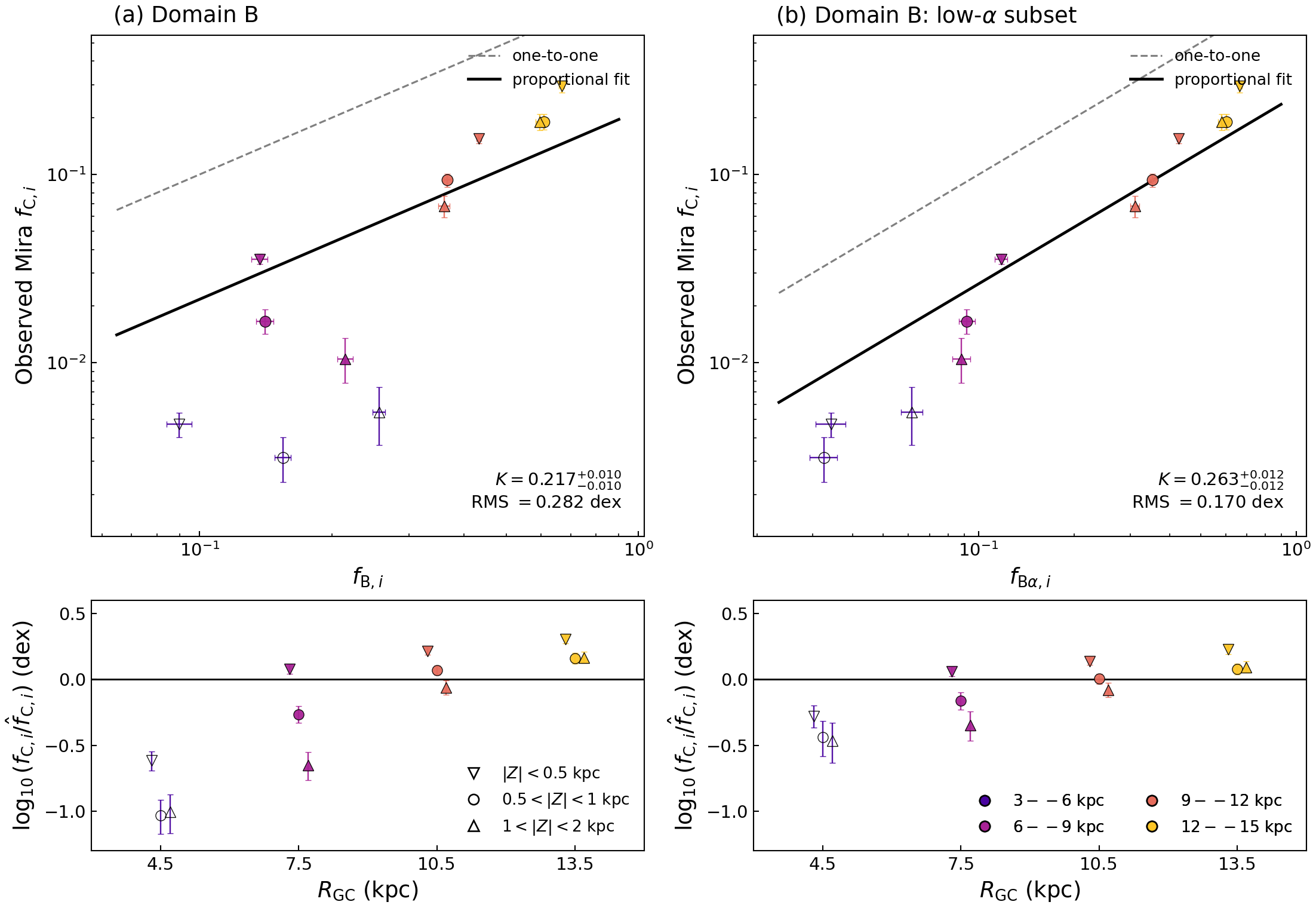}
 \end{center}
\caption{Same as figure~\ref{fig:a_alpha_prediction}, but for domain B:
$f_{{\rm B},i}$ (left) and $f_{{\rm B}\alpha,i}$ (right). The broader
literature-based CSP interval follows the relative spatial ordering, and its
low-$\alpha$ intersection reduces the logarithmic RMS. The fitted
normalizations differ from those of domain A; they are not used to select
a preferred CSP domain. The inner cells are again excluded from fitting.
{Alt text: Two log-log panels and two residual panels compare the observed
C-rich Mira fraction with the broader literature-based domain fraction
before and after a low-alpha restriction. The latter has less scatter, but
both fitted lines lie well below the one-to-one relation.}}
\label{fig:b_alpha_prediction}
\end{figure*}

The broader domain B also follows the relative spatial ordering
(figure~\ref{fig:b_alpha_prediction}). Its larger APOGEE population fractions
lead to smaller fitted normalizations. The low-$\alpha$ restriction reduces
the RMS under both uncertainty treatments and gives the smallest RMS of the
four proxies in the resampled comparison.
Because $\alpha$ abundance also correlates with population age and Galactic
structure, this improvement alone does not isolate an oxygen-abundance effect.

Table~\ref{tab:csp_resampling} compares fits using the nominal catalog
values with those including catalog resampling and measurement errors.
We adopt the medians of the 10,000 resampled-plus-errors realizations as
our main results for $K$ and the residual RMS; the nominal fits provide
a sensitivity comparison.

The domain-A normalizations decrease by approximately a factor of two,
mainly because the 0.15-dex age perturbations scatter more stars from the
abundant older population into the narrow domain than out of it.
Tests with 200 realizations each, varying only ages or retaining all other
uncertainties with ages fixed, confirm that age errors dominate this change.
The changes for domain B are smaller. These results remain conditional on
the error model; perturbing measured ages does not recover the true-age distribution.

\begin{table}
\tbl{Proportional fits with and without catalog resampling and measurement perturbations.}{%
\setlength{\tabcolsep}{3pt}
\begin{tabular}{lcccc}
\hline
 & \multicolumn{2}{c}{Nominal} & \multicolumn{2}{c}{Resampled + errors}\\
Model & $K$ & RMS (dex) & $K$ & RMS (dex)\\
\hline
A & 2.448 & 0.303 & $1.102^{+0.059}_{-0.058}$ & $0.242^{+0.037}_{-0.033}$\\
A + low-$\alpha$ & 2.651 & 0.280 & $1.240^{+0.070}_{-0.068}$ & $0.201^{+0.036}_{-0.031}$\\
B & 0.251 & 0.261 & $0.217^{+0.010}_{-0.010}$ & $0.282^{+0.035}_{-0.030}$\\
B + low-$\alpha$ & 0.295 & 0.163 & $0.263^{+0.012}_{-0.012}$ & $0.170^{+0.033}_{-0.028}$\\
\hline
\end{tabular}}\label{tab:csp_resampling}
\begin{tabnote}
All fits use the same nine cells at $6\leq R_{\rm GC}<15$ kpc,
a 0.5-Gyr age floor, and equal-cell
logarithmic residuals. Without resampling, both catalogs retain their
measured values and nominal memberships. The resampled-plus-errors
columns are our main results; the nominal fits provide a sensitivity
comparison. With resampling and errors,
we give medians and 16th--84th percentiles of 10,000 joint
realizations, including the 0.15-dex APOGEE age perturbation, abundance
errors, and distance perturbations in both catalogs. Thus this is not
an age-only comparison. The three cells at $3\leq R_{\rm GC}<6$ kpc
do not enter either the normalization or the reported RMS.
The intervals omit systematic age-scale,
selection-function, and stellar-model uncertainties. The large sensitivity
of $K$ to the uncertainty treatment is not included in these intervals.
The RMS describes residuals after refitting $K$, not a total error budget;
systematic uncertainty in the absolute mapping may exceed it. An $\alpha$
restriction applies to the numerator, not to the denominator.
\end{tabnote}
\end{table}

The common $0.50\leq A_G<2.0$~mag selection lowers all four MC median
normalizations by about 9.5\%, comparable to the 11\% decrease in the
integrated Mira fraction. Each RMS changes by less than 0.004~dex, so
the broad spatial trends persist despite the sensitivity of $K$ to the Mira definition.

Both domains thus capture the broad spatial variation of the Mira fractions,
and restricting them to low-$\alpha$ stars improves the agreement. After
propagating sampling and measurement uncertainties, the residual RMS
in the nine fitted cells spans 0.17--0.28~dex across the four prescriptions,
corresponding to typical multiplicative discrepancies of about 1.5--1.9.
This RMS measures residuals after refitting $K$, rather than the total
uncertainty in the absolute population-to-Mira mapping. The large sensitivity
of $K$ to the error treatment indicates additional systematic uncertainty,
not captured by the MC intervals, that may exceed the RMS.
Together with the larger inner-cell overpredictions, this limits quantitative prediction.
Neither proximity of $K$ to unity nor a smaller RMS alone establishes a
physically preferred domain: the normalization also depends on evolutionary
flux, Mira residence times, and relative survey selection. We retain both
domains as alternative population descriptions.

The large scatter among the inner-disk cells remains poorly explained.
As a sensitivity check, we shifted both age boundaries of each CSP domain
by $\pm0.1$~dex in $\log_{10}(t/\mathrm{yr})$, retaining the full APOGEE
comparison population older than 0.5~Gyr in each cell as the denominator
of the population fractions and refitting the proportionality constant
using the same nine outer cells for each prescription. In the inner disk
($3\leq R_{\rm GC}<6$~kpc), the largest relative change in the median
predicted fraction is about 39\% (approximately 0.14~dex); the maximum
over all 12 cells is also about 39\%. These shifts leave substantial
inner-disk mismatches. For the low-$\alpha$ domain A, the RMS in the fitted
cells changes from 0.20~dex to 0.23~dex and 0.18~dex for the younger and older
shifts, respectively; for the low-$\alpha$ domain B it changes from
0.17~dex to 0.17~dex and 0.19~dex, respectively. Boundary shifts therefore change the agreement modestly
but do not resolve the inner-disk scatter.

If carbon-star production depends more strongly on oxygen abundance than
is represented by our binary low-/high-$\alpha$ separation, accounting for
this dependence could improve the predicted variation with distance from
the Galactic plane. Testing this possibility requires further study of how oxygen abundance
affects stellar evolution and carbon-star production. 

Binary evolution introduces another uncertainty in this comparison.
The C-rich Mira in the old globular
cluster Lyng{\aa}~7 has a proposed merger origin \citep{feast2013}, and related
possibilities have been discussed for inner-Galaxy C-rich Miras
(\cite{matsunaga2017}; SM23). Such channels can still pass through the TP-AGB
phase but are absent from our single-star CSP selection. Even a small
number of such objects could appreciably affect the inferred fractions
in disk cells containing few C-rich Miras. The present counts do not
isolate this contribution, and an additive channel alone cannot explain
negative residuals relative to the fitted relation.

\section{Conclusions}\label{sec:conclusions}

We used Galactic Mira fractions and an age-selected APOGEE
comparison sample to test how two CSP-domain descriptions relate to
the observed carbon-rich Mira fraction. We find:

\begin{enumerate}
 \item The Galactic-disk C-rich Mira fraction generally rises with
 Galactocentric cylindrical radius $R_{\rm GC}$. At $R_{\rm GC}\geq6$~kpc,
 $f_{\rm C}$ decreases with $|Z|$, except that the two upper layers are
 indistinguishable within the errors at 12--15~kpc. The sparse innermost
 radial bin is not monotonic.

 \item The effective vertical scale height decreases toward longer periods
 for both chemistry classes, supporting broadly comparable period--age
 trends. The differing period intervals and the possible chemistry-dependent
 differences discussed in appendix~\ref{app:period_age} preclude inferring
 quantitatively identical relations from the similar scale heights.
 The vertical behavior of $f_{\rm C}$ therefore
 includes a demographic contribution from period-dependent population
 stratification.

 \item We compare a relatively narrow PARSEC+COLIBRI-based domain A and a
 broader literature-based domain B, both with a 0.5-Gyr age floor.
 Their APOGEE population fractions trace the broad spatial ordering of
 $f_{\rm C}$, but the absolute normalization depends on the CSP domain,
 amplitude selection, and uncertainty treatment. We adopt the medians of
 the 10,000 resampled-plus-errors realizations as our main normalization
 and RMS results; the nominal fits serve as a sensitivity comparison.
 For domain A, the 0.15-dex age perturbations dominate the approximately
 factor-of-two normalization shift; the changes for domain B are smaller
 (table~\ref{tab:csp_resampling}). The RMS of 0.17--0.28~dex over the nine
 fitted cells at $R_{\rm GC}\geq6$~kpc describes residuals after refitting
 $K$. The sensitivity of the absolute mapping indicates additional
 systematic uncertainty, not captured by the MC intervals, that may
 exceed this RMS. Together with larger inner-cell discrepancies, this
 limits quantitative prediction.

 \item A low-$\alpha$ requirement reduces the logarithmic RMS in the fitted cells for
 both domains, with or without resampling.
 This common improvement is more robust than choosing a domain from its
 normalization. We do not determine which domain is physically superior.
\end{enumerate}

This population-level comparison necessarily simplifies the continuous
probability of carbon-star production into a zero--one CSP selection, uses APOGEE
red giants as tracers of the Mira progenitor population, and absorbs
evolutionary lifetimes and survey-selection effects into the proportional
mapping. Despite these limitations, this study demonstrates a new way to
connect large-scale stellar age--metallicity data with the observed balance
of O-rich and C-rich Miras.

The same population-level framework can be extended to nearby galaxies by
combining their stellar-population age and elemental-composition data with
Mira catalogs and C-rich/O-rich classifications.
The experimental period--age comparison in appendix~\ref{app:period_age}
illustrates how the adopted CSP domain affects the inferred C-rich Mira ages.
A complementary next step is to establish independently calibrated
period--age relations for both O-rich and C-rich Miras. These
relations would make it possible to measure the C-rich-to-O-rich Mira ratio as
a function of age and to compare that age-resolved ratio among populations
with different elemental compositions, thereby isolating the composition
dependence of carbon-star production more directly.

Gaia DR4's 66-month time baseline and epoch photometry\footnote{Gaia DR4
overview: \url{https://www.cosmos.esa.int/web/gaia/dr4}.}
should improve Mira periods and amplitudes and help reassess aliases near
190 and 380~d. Its expanded XP information should also improve chemistry
classification and, where usable spectra extend to fainter and more
reddened Miras, could reduce the relative-completeness concern, while
the optical detection limit will remain relevant.

\begin{ack}
We thank the anonymous referees for a careful reading of the manuscript and
for comments that improved the clarity of the presentation and the analysis itself substantially.
This work was supported by NAOJ JASMINE Scientific Research Grant Code 2024-01.
This work makes use of photometric data from the Optical Gravitational Lensing Experiment (OGLE).
This work has also made use of data from the European Space Agency (ESA) mission Gaia,
processed by the Gaia Data Processing and Analysis Consortium (DPAC);
funding for DPAC has been provided by national institutions, in particular
those participating in the Gaia Multilateral Agreement. This publication makes
use of data products from WISE and NEOWISE, projects involving
the Jet Propulsion Laboratory/California Institute of Technology and
the University of California, Los Angeles, funded by NASA.
This publication also makes use of data products from the Two Micron All Sky Survey (2MASS),
a joint project of the University of Massachusetts and the Infrared Processing
and Analysis Center/California Institute of Technology, funded by NASA and
the National Science Foundation. This research has made use of the SIMBAD database,
operated at CDS, Strasbourg, France.
This work made use of data from the Apache Point Observatory Galactic Evolution Experiment
(APOGEE-2) of the Sloan Digital Sky Survey IV (SDSS-IV). Funding for SDSS-IV has been
provided by the Alfred P. Sloan Foundation, the U.S. Department of Energy Office of Science,
and the Participating Institutions. SDSS-IV is managed by the Astrophysical Research Consortium
for the Participating Institutions of the SDSS Collaboration;
the Participating Institutions are listed at \url{https://www.sdss.org/collaboration/affiliations/}.

N.M. acknowledges the use of generative artificial intelligence
tools during the preparation of this work. Specifically,
ChatGPT including Codex was used to improve the grammar, clarity, and
readability of the manuscript, and also for code development
and refinement. No other generative AI tools
were used. The scientific interpretation, verification of the analyses,
and final contents of the manuscript remain the responsibility of the author.
Access to OpenAI tools was supported in part by the ChatGPT
for Academic Researchers program.
\end{ack}

\section*{Data availability}
The analysis uses public OGLE, Gaia DR3, AllWISE/NEOWISE, APOGEE DR17 allStarLite,
DistMass, and published Mira catalogs. 
The machine-readable catalog of 59,527 objects (XP-classified O-rich and Gold C-rich Miras),
including derived distances, formal uncertainties, adopted photometry, and
the disk-$f_{\rm C}$ usage flag, is provided as a ZIP archive in the
supplementary data accompanying the online version of this article.

\section*{Supplementary data}
The supplementary ZIP archive contains the complete Galactic Mira catalog
(\texttt{miras.dat}) and its column descriptions and notes (\texttt{ReadMe.txt}).

\appendix
\section{Distance calibration and validation details}
\label{app:distance_calibration}

This appendix details the photometric processing, LMC PL/PLC calibration,
individual distance estimation and acceptance criteria, and distance-scale
validation described in section~\ref{sec:Miras_in_galaxies}. It also
documents the released Galactic distance catalog.

\subsection{Mean infrared photometry}
\label{app:mean_photometry}

The Galactic distance inputs combine single-epoch 2MASS $JHK_{\rm s}$
photometry with $W_1W_2$ measurements selected independently for each band.
We require 2MASS quality flags A, B, or C and finite, positive measurement
errors in all three near-infrared bands, which are required by the adopted
PL/PLC formulations. Objects failing this condition receive no distance.
AllWISE upper limits and WISE bands without finite, positive measurement
errors are omitted; the remaining valid bands enter the fit.
For O-rich PL fits, each band must also have a measurement error below 0.5~mag.
The AllWISE upper-limit flag applies only when AllWISE catalog photometry is used,
not to an independently measured time-series mean.
Our WISE/NEOWISE time-series analysis covers the Galactic C-rich Miras
targeted for the disk analysis and the OGLE O-rich and C-rich samples in
both Clouds. Galactic O-rich stars use published means from
\citet{iwanek2023} or corrected AllWISE catalog photometry.

We filter the WISE/NEOWISE exposures \citep{wright2010,mainzer2014}
using frame and photometric-quality flags and correct them for the
documented bright-source saturation bias.
Saturated measurements outside the applicable correction-table range are
excluded from the mean fit, without extrapolating the correction. We
start a new visibility window whenever successive measurements are separated
by more than 50~d, and represent each window by its median corrected flux. At
the externally supplied OGLE or Gaia period, we fit these fluxes with one
harmonic for 5--7 windows or two harmonics for at least 8 windows. The
constant coefficient gives the cycle-mean flux. With fewer than five windows,
or if the harmonic fit is ill-conditioned, we instead use the unweighted
mean of the window fluxes.
The mean-photometry uncertainty includes the difference between the fitted
mean and the unweighted visibility-window flux mean as a phase-sampling
sensitivity.

For Galactic distance inputs, a mean derived here is eligible only when
it comes from a Fourier fit with at least eight visibility windows, a mean
error below 0.1~mag, at least five occupied bins out of ten equal phase bins,
a maximum phase gap no larger than 0.35 cycle, and a phase resultant no
larger than 0.5. The phase resultant is the magnitude of the mean unit
vector of the sampled phases. We also require a condition number below
100 for the Fourier design matrix to exclude numerically unstable fits.
For the Clouds we additionally
require a baseline of at least two years, no exposure beyond the applicable
saturation-correction range, and no crowding warning from multiple
detections in the target cone at an epoch.

For every series analyzed here, we also test for long-term variations.
We smooth the residuals after subtracting
the periodic model with a phase-balanced moving average of base width
$\max(P/2,300\ {\rm d})$. Sparse windows are expanded to include at least
three visits spanning 0.25 cycle where possible; occupied bins among four
phase bins receive equal weight. We define $\Delta_{\rm trend}$ as the
90th minus the 10th percentile of the smoothed residuals and reject a band
when $\Delta_{\rm trend}>0.30$~mag. Paired Cloud solutions with and without
a trend-affected band show no evident increase in distance bias below
this threshold. In the
0.30--0.50~mag bin, however, removing the band produces a median absolute
change of 0.13~mag in the modulus. The cutoff limits large individual changes.

For each Galactic band, we first adopt an eligible mean derived here.
If none is available, we use the published time-series mean of \citet{iwanek2023}
where available, and otherwise an empirically corrected AllWISE profile-fit magnitude.
The AllWISE correction is magnitude-dependent and is derived from stars
in common with the Iwanek sample. For corrected AllWISE measurements,
we add its residual scatter (0.235~mag in $W_1$ and 0.180~mag in $W_2$)
in quadrature to the measurement error before fitting either PL or PLC distances. A band rejected for long-term variability is
excluded entirely, with no published-mean or AllWISE substitution.
Among the Galactic C-rich Miras in the released distance catalog, this
excludes 408 $W_1$ and 39 $W_2$ measurements in 425 distinct stars;
their distances use the remaining bands, always including $JHK_{\rm s}$.

Long-term trends are uncommon among LMC O-rich Miras:
only 7 of 395 (1.8\%) with an otherwise distance-quality WISE mean have
$\Delta_{\rm trend}>0.30$~mag in either band, compared with 223 of 1008
(22.1\%) C-rich Miras.
This low incidence motivates using published means or corrected AllWISE
magnitudes for Galactic O-rich stars without our own exposure-level trend
check. Undetected trends remain a limitation at both short and long periods.

Both Cloud samples use only accepted WISE/NEOWISE means derived here,
with no AllWISE fallback. Their near-infrared inputs are intensity means:
IRSF time-series means for the SMC \citep{ita2021} and phase-corrected
2MASS measurements for the LMC.
The LMC $JHK_{\rm s}$ processing begins with a $2''$ positional match to
2MASS. Of the 1,663 OGLE Miras, 1,659 have a counterpart and 1,476 have
high-quality measurements in all three bands: an unambiguous match within
$1''$, photometric quality A, B, or C, and contamination flag zero in each band.

To correct the LMC 2MASS measurements for pulsation phase, we fit Fourier
templates to the OGLE-III $I$-band photometry at both the original catalog
period and the period revised by \citet{iwanek2021}. The latter comes from
the combined OGLE-II, III, and IV light curve spanning 1996--2020; we do
not refit that extended time series. We adopt the period giving the smaller
robust residual for the OGLE-III data: the original period for 1,019 stars
and the revised period for 644. At the 2MASS epoch, we require the phases
from the two trial periods to agree within 0.1 cycle, using the shortest
separation modulo one cycle. Stars failing this criterion are excluded
from both the PL and PLC calibration samples.

We use the chemistry-dependent phase lags and amplitude ratios of
\citet{iwanek2021} to convert the adopted optical template to each
near-infrared band. Let $I_{\rm F}(\phi)$ be the fitted OGLE light curve and
$\overline I_{\rm F}$ its constant Fourier coefficient. We define
$\Delta m_\lambda(\phi)=r_\lambda
[I_{\rm F}(\phi-\delta\phi_\lambda)-\overline I_{\rm F}]$, where
$r_\lambda$ and $\delta\phi_\lambda$ are the wavelength-dependent amplitude
ratio and phase lag. Thus $\Delta m_\lambda$ is the OGLE template shifted in
phase and rescaled in amplitude to represent band $\lambda$. If
$m_{\lambda,{\rm obs}}$ is the single-epoch magnitude, the adopted intensity
mean is
\begin{equation}
 \langle m_\lambda\rangle_{\rm int}
 =m_{\lambda,{\rm obs}}-\Delta m_\lambda(\phi_{\rm 2MASS})
 -2.5\log_{10}\left\langle
 10^{-0.4\Delta m_\lambda(\phi)}\right\rangle_\phi ,
 \label{eq:lmc_2mass_phase_correction}
\end{equation}
where the second term removes the template displacement at the 2MASS
epoch and the final term gives the intensity-mean correction.

\subsection{LMC PL and PLC calibration}
\label{app:lmc_calibration}

\begin{figure}
 \begin{center}
  \includegraphics[width=0.82\columnwidth]{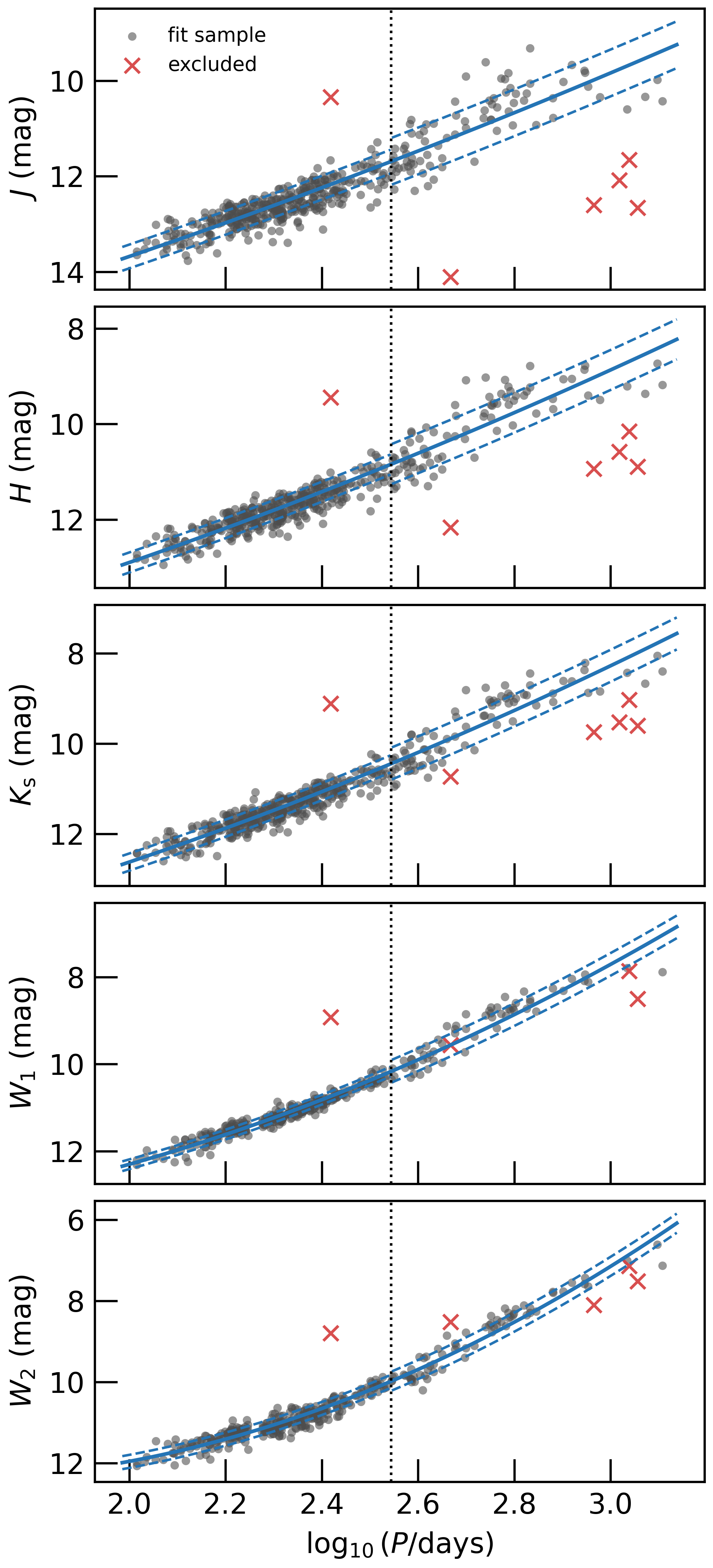}
 \end{center}
\caption{All-period quadratic PL fits to the LMC O-rich Miras in
$JHK_{\rm s}W_1W_2$. Crosses mark the five red objects and the extreme
luminosity outlier excluded from the fits. Solid curves show the adopted
relations, dashed curves show plus or minus the RMS measured separately
below and above 350~d, and the vertical dotted line marks 350~d.
{Alt text: Five period--magnitude panels show O-rich Miras, quadratic fits,
excluded objects, and period-dependent RMS bands.}}
\label{fig:lmc_o_pl_relations}
\end{figure}

The different wavelength-dependent sequences of O-rich and C-rich Miras
motivate PL and PLC relations, respectively \citep{ita2011}.
We adopt $\mu_{\rm LMC}=18.477$~mag \citep{pietrzynski2019} without
individual geometry or interstellar-extinction corrections.
According to the reddening map of \citet{skowron2021}, the median LMC reddening
is small: $E(J-H)\simeq0.03$~mag and $E(H-K_{\rm s})\simeq0.02$~mag.
Both calibrations use the same spatial split:
the LMC sample's right-ascension and declination ranges are divided into
four equal-width bins each, with the four diagonal cells reserved for
validation and the other twelve for training. Coefficients are fitted by
unweighted least squares to the training sample only. Define
$x=\log_{10}(P/{\rm day})-2.3$. For O-rich Miras the adopted relation in
each band is
\begin{equation}
 M_{\lambda,{\rm O}}=a_\lambda+b_\lambda x+q_\lambda x^2.
 \label{eq:lmc_pl_o}
\end{equation}
The all-period quadratic form includes the long-period curvature rather than
extrapolating the short-period sequence. The brightward curvature at
long periods is expected to reflect the contribution of relatively massive
AGB stars brightened by hot-bottom burning \citep{Ventura-2015}. Five unusually red objects with
phase-corrected $J-K_{\rm s}>2.5$~mag (discussed already, e.g., in
\cite{whitelock2003}) and one
extreme luminosity outlier (OGLE-LMC-LPV-85382)
are excluded from the fits. The ordinary RMS of the phase-corrected
calibration residuals is evaluated over the combined training and validation
samples, separately below and above 350~d, for the table and figure.
Table~\ref{tab:lmc_o_pl_coefficients} lists the fitted coefficients and
figure~\ref{fig:lmc_o_pl_relations} shows the resulting O-rich PL
sequences.

\begin{table}
\tbl{Quadratic PL relations for LMC O-rich Miras.}{%
\begin{tabular}{lrrrrr}
\hline
Band & $a$ & $b$ & $q$ & $\sigma_{<350}$ & $\sigma_{\geq350}$ \\
 & (mag) & & & (mag) & (mag) \\
\hline
$J$ & -5.863 & -3.680 & -0.406 & 0.249 & 0.490 \\
$H$ & -6.670 & -3.810 & -0.551 & 0.210 & 0.419 \\
$K_{\rm s}$ & -7.002 & -4.040 & -0.751 & 0.190 & 0.354 \\
$W_1$ & -7.244 & -4.003 & -1.473 & 0.112 & 0.260 \\
$W_2$ & -7.420 & -3.778 & -2.583 & 0.161 & 0.236 \\
\hline
\end{tabular}
}
\label{tab:lmc_o_pl_coefficients}
\begin{tabnote}
The relation is $M_\lambda=a+b x+q x^2$, where $x=\log_{10}(P/{\rm day})-2.3$. The two scatters are ordinary RMS values about the fitted relation after the exclusions described in the text.
\end{tabnote}
\end{table}

\begin{figure*}
 \begin{center}
  \includegraphics[width=0.72\textwidth]{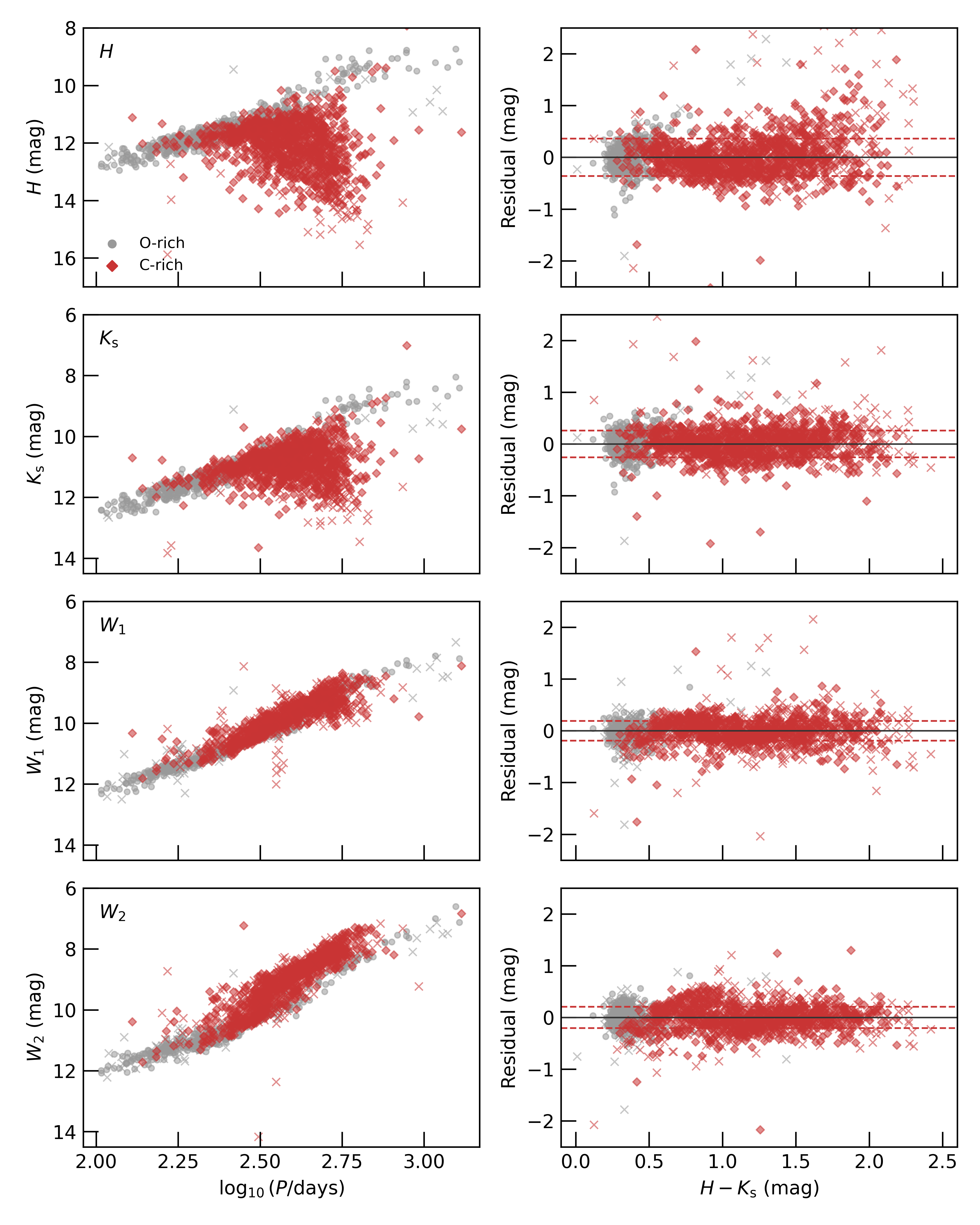}
 \end{center}
\caption{Adopted C-rich PLC relations and residual diagnostics. O-rich
Miras are gray circles and C-rich Miras are red diamonds; crosses denote measurements not
retained in the relevant calibration sample. Dashed lines in the residual
panels show plus or minus the robust spatial-validation RMS. The displayed
color range is $-0.1<H-K_{\rm s}<2.6$~mag.
{Alt text: Four rows compare period--magnitude distributions and PLC
residuals for gray O-rich and red C-rich LMC Miras.}}
\label{fig:lmc_c_plc_relations}
\end{figure*}

For C-rich Miras, the intrinsic color excludes foreground interstellar
extinction but retains circumstellar reddening and emission. We use
$J-H$ for the $H$-band PLC relation and $H-K_{\rm s}$ for the other relations.
With $c=C_{0,\lambda}-c_{0,\lambda}$, where $c_{0,\lambda}$ is a fixed color pivot,
we fit
\begin{equation}
 M_\lambda=a_\lambda+b_\lambda x+q_\lambda x^2
 +d_\lambda c+e_\lambda c^2+h_\lambda xc.
 \label{eq:lmc_plc_c}
\end{equation}
Candidate terms of each PLC relation are selected by the unclipped
training-sample Akaike information criterion (AIC), and the
predictive scatter is evaluated on a disjoint spatial validation sample.
The candidate models allow color curvature and period--color interaction;
a period-squared term is considered only for $W_2$ and is selected there.
The robust RMS is
$1.4826\,{\rm median}|\epsilon-{\rm median}(\epsilon)|$, where $\epsilon$
is the magnitude residual in the validation sample; it is a robust scatter
estimate rather than the ordinary root-mean-square residual.
Table~\ref{tab:lmc_c_plc_coefficients} lists the adopted PLC coefficients,
and figure~\ref{fig:lmc_c_plc_relations} shows the relations and their
residual diagnostics.

\begin{table}
\tbl{Adopted PLC relations for LMC C-rich Miras.}{%
\scriptsize
\setlength{\tabcolsep}{2.5pt}
\begin{tabular}{llrrrrrrrr}
\hline
Band & Color & $a$ & $b$ & $q$ & $c_0$ & $d$ & $e$ & $h$ & $\sigma_{\rm val}$ \\
\hline
$H$ & $J-H$ & -5.430 & -4.118 & 0.000 & 1.506 & 2.463 & 0.307 & -0.349 & 0.361 \\
$K_{\rm s}$ & $H-K_{\rm s}$ & -6.580 & -4.270 & 0.000 & 1.158 & 1.448 & 1.003 & -0.624 & 0.258 \\
$W_1$ & $H-K_{\rm s}$ & -7.713 & -3.825 & 0.000 & 1.130 & -0.308 & 0.680 & 0.251 & 0.191 \\
$W_2$ & $H-K_{\rm s}$ & -8.700 & -1.387 & -5.333 & 1.207 & -1.363 & 0.679 & 1.902 & 0.208 \\
\hline
\end{tabular}
}
\label{tab:lmc_c_plc_coefficients}
\begin{tabnote}
The relation is $M_\lambda=a+b x+q x^2+d c+e c^2+hxc$, where $x=\log_{10}(P/{\rm day})-2.3$ and $c=C_0-c_0$. The last column is the robust RMS in the spatial validation sample.
\end{tabnote}
\end{table}

We assess the omitted geometry and interstellar extinction by refitting the
relations with unchanged samples. Each calibrator is moved to the LMC center
using the DEB-based
inclined plane with $i=25.0^\circ$, line-of-nodes position angle
$132^\circ$, and $(\alpha_0,\delta_0)=(80.05^\circ,-69.30^\circ)$
\citep{pietrzynski2019,riess2019}. The correction has a mean of $-0.0066$~mag and
a standard deviation of 0.019~mag. We use the red-clump extinction map of
\citet{skowron2021} with $A(K_{\rm s})=0.24E(V-I)$, based on the $R_V=3.1$
coefficients of Schlafly and Finkbeiner (\yearcite{schlafly2011}), and the
infrared extinction law of \citet{xue2016};
we also repeat the fit with coefficients 0.20 and 0.30.

The combined corrections shift the O-rich single-relation target moduli
by $+0.085$, $+0.053$, $+0.036$, $+0.025$, and $+0.021$~mag in
$J,H,K_{\rm s},W_1,W_2$, respectively. These shifts are reproduced by
$\Delta\mu+R_\lambda\Delta A(K_{\rm s})$, with
$\Delta\mu=+0.0078$~mag and $\Delta A(K_{\rm s})=+0.0286$~mag. Thus the
omitted mean extinction is absorbed primarily by the fitted extinction,
whereas geometry affects the distance scale. The C-rich single-relation
shifts range from $-0.022$ to $+0.035$~mag. The validation scatter does not
improve systematically. Varying
$A(K_{\rm s})/E(V-I)$ from 0.20 to 0.30 changes a median single-relation shift
by at most 0.032~mag. We retain the common-distance calibration: these
corrections neither locate individual Miras relative to the dust layer nor
describe circumstellar extinction, the LMC bar, warp, or population thickness.

\subsection{Individual distance estimation and acceptance criteria}
\label{app:distance_estimation}

We solve equation~(\ref{eq:mw_distance_model}) jointly for $\mu_0$ and
$A(K_{\rm s})$ using all valid relations. The O-rich PL magnitudes depend
only on period, giving a two-parameter generalized least-squares fit.
For C-rich Miras,
the intrinsic color is either
$(H-K_{\rm s})_0=(H-K_{\rm s})-(R_H-R_{K_{\rm s}})A(K_{\rm s})$ or
$(J-H)_0=(J-H)-(R_J-R_H)A(K_{\rm s})$. The extinction ratios are
$(R_J,R_H,R_{K_{\rm s}},R_{W_1},R_{W_2})=(2.72,1.60,1.00,0.591,0.463)$
\citep{xue2016}.
A separate $J$-band equation is implied by the $H$-band PLC relation and
$J-H$, so the C-rich five-band formulation uses four independent luminosity relations.

The residual covariance for Galactic targets is evaluated using
uncorrected LMC 2MASS photometry about the fixed, phase-corrected PL/PLC
relations, matching the single-epoch nature of the Galactic inputs.
The ordinary RMS of these residuals replaces the phase-corrected calibration scatter;
no independent phase-error floor is added.
For O-rich stars, the ordinary RMS values in $(J,H,K_{\rm s})$ are
$(0.298,0.285,0.253)$~mag below 350~d and
$(0.496,0.494,0.427)$~mag at longer periods. The $JHK_{\rm s}$ residual
covariance uses these RMS values and the correlations measured separately
in the two period regimes. WISE residuals retain their mean-photometry RMS,
with zero residual covariance with other bands.
For C-rich stars, using single-epoch 2MASS magnitudes and colors gives
ordinary RMS values of $(0.457,0.367,0.242,0.293)$~mag in
$(H,K_{\rm s},W_1,W_2)$, respectively. The WISE magnitudes remain
time-series means, but their PLC predictions depend on the single-epoch
$H-K_{\rm s}$ color. The C-rich residual covariance includes the
correlations between equations sharing colors, including the WISE PLC
equations. Photometric measurement and period errors are propagated and
added to this residual covariance.

For a trial $A\equiv A(K_{\rm s})$, relation $\lambda$
gives the modulus
\begin{equation}
 \mu_{0,\lambda}(A)=m_\lambda-R_\lambda A
 -M_\lambda[P,C_{0,\lambda}(A)].
 \label{eq:c_mira_relation_modulus}
\end{equation}
Let $\boldsymbol{\mu}_0(A)$ collect these relation-specific moduli,
$\boldsymbol{\Sigma}$ be their covariance matrix, and $\boldsymbol{1}$ be a
vector of ones. At fixed $A$, their generalized least-squares common modulus
is
\begin{equation}
 \overline{\mu}_0(A)=
 \frac{\boldsymbol{1}^{\mathsf T}\boldsymbol{\Sigma}^{-1}
       \boldsymbol{\mu}_0(A)}
      {\boldsymbol{1}^{\mathsf T}\boldsymbol{\Sigma}^{-1}
       \boldsymbol{1}},
 \label{eq:c_mira_profile_modulus}
\end{equation}
and the profiled objective is
\begin{equation}
 \chi^2_{\rm prof}(A)=
 [\boldsymbol{\mu}_0(A)-\overline{\mu}_0(A)\boldsymbol{1}]^{\mathsf T}
 \boldsymbol{\Sigma}^{-1}
 [\boldsymbol{\mu}_0(A)-\overline{\mu}_0(A)\boldsymbol{1}].
 \label{eq:c_mira_profile_chisq}
\end{equation}
For C-rich Miras the photometric derivatives
depend on the dereddened colors, so we update the covariance iteratively,
holding it fixed during each minimization over $A$.
The formal solution adopts $\overline{\mu}_0(A)$ at the resulting minimum.

For an O-rich Mira, a formal extinction in $0\leq A(K_{\rm s})\leq5$~mag
is retained. Negative values are fixed at zero and we
recompute the common modulus using equation~(\ref{eq:c_mira_profile_modulus})
with the color-independent PL magnitudes. Values above 5~mag are rejected.
Such large interstellar extinction is not expected for the optically
classified SM23 sample. With the adopted photometric-quality cuts, no
initial O-rich or C-rich fit reaches the 5-mag upper limit.

C-rich distances are first fitted without the physical non-negativity or
intrinsic-color constraints. This initial search uses a numerical interval
$-2\leq A(K_{\rm s})\leq5$~mag; a minimum at either endpoint is rejected
before applying the color constraints. For each color $C\in\{J-H,H-K_{\rm s}\}$, let
$[C_{\min},C_{\max}]$ be the intersection of the 1st--99th-percentile
(p01--p99) training-sample ranges of the adopted PLC relations using that color.
We require the one-sigma interval of the dereddened color to overlap this
calibration range. We assign the color uncertainty
\begin{equation}
 \sigma_C^2=\sigma_{C,{\rm phot}}^2+\sigma_{C,{\rm phase}}^2
            +k_C^2\sigma_{A,{\rm formal}}^2,
 \label{eq:c_mira_color_error}
\end{equation}
where $\sigma_{C,{\rm phot}}$ is the catalog measurement error,
$\sigma_{C,{\rm phase}}$ is the robust scatter of the LMC color phase
corrections (0.063 and 0.041~mag for C-rich $J-H$ and $H-K_{\rm s}$),
and $\sigma_{A,{\rm formal}}$ comes from the initial fit.
Here $k_C=R_J-R_H$ for $J-H$ and $k_C=R_H-R_{K_{\rm s}}$ for
$H-K_{\rm s}$, so $C_0=C_{\rm obs}-k_C A$.
These uncertainties are held fixed when constructing the allowed interval.
This quadrature prescription neglects covariance between the observed color
and the fitted extinction, which share the same magnitudes; it is an
approximation for the color-domain check.

The overlap condition for each color is equivalent to
\begin{equation}
 \frac{C_{\rm obs}-C_{\max}-\sigma_C}{k_C}
 \leq A \leq
 \frac{C_{\rm obs}-C_{\min}+\sigma_C}{k_C}.
 \label{eq:c_mira_color_extinction_interval}
\end{equation}
The intersection of these intervals for both colors with $A\geq0$ defines
$[A_{\min},A_{\max}]$. The C-rich upper bound follows from these color
conditions; the O-rich 5-mag rejection limit is not imposed.
If the intersection is empty, we reject the solution.
Otherwise, the formal minimum of equation~(\ref{eq:c_mira_profile_chisq})
is retained if its extinction lies in this interval. If it lies outside,
we move $A$ to the nearest allowed endpoint and reprofile $\mu_0$ there
using equation~(\ref{eq:c_mira_profile_modulus}). The endpoint is selected
in extinction, rather than by minimizing the distance.

Both unchanged and boundary-adjusted solutions must pass the final
acceptance criteria. Required period and $JHK_{\rm s}$ information must be
available, the solution must be finite, and the adopted distance must
satisfy $0.1\leq d\leq100$~kpc. We require reduced $\chi^2\leq9$ whenever
the fit has positive residual degrees of freedom. C-rich solutions must
satisfy the color-overlap conditions and pass two checks for ambiguity within the
allowed extinction interval: at most one root of the near-infrared
PLC-modulus equality and at most one local minimum of the full profiled
objective, including constrained minima at the endpoints. For the latter
check the covariance is held fixed at the fitted solution.
A failure of any applicable criterion leaves the object without an adopted
distance or a dust-map-based replacement. Satellite and Galactic-disk
selections are applied subsequently (subsections~\ref{subsec:mw_sample}
and \ref{subsec:mw_spatial_selection}).

Separately from the empirical RMS, the five red O-rich Miras excluded from
the LMC PL fits motivate an additional long-period model uncertainty.
Their wavelength-dependent residuals indicate limitations of applying the
interstellar extinction law to circumstellar dust. We add a rounded
0.30-mag term in quadrature to the fitted distance-modulus error for
O-rich Miras with $P\geq350$~d, in both the Galactic sample and the Cloud
validation tests.
The 350-d division changes the error model, not the available-band policy.
These individual formal errors enter the subsequent Monte Carlo distance
perturbations; the common distance-scale systematic specified in
subsection~\ref{subsec:distance_validation} is not added to them.

\subsection{Validation of the distance scale}
\label{app:distance_validation}

For the Cloud tests reported in subsection~\ref{subsec:distance_validation},
the SMC IRSF magnitudes are transformed to the 2MASS system and assigned
0.05-mag errors per band; OGLE periods are treated as exact.
The fits use mean-photometry residual scatters. For O-rich Miras these
are listed in table~\ref{tab:lmc_o_pl_coefficients}; near-infrared residual
correlations are retained from the uncorrected LMC measurements, with zero
residual covariance involving WISE. The additional 0.30-mag long-period
modulus uncertainty is retained.

The fitted moduli are corrected to the Cloud centers using the LMC plane
specified in appendix~\ref{app:lmc_calibration} and the SMC DEB plane
adopted by \citet{breuval2024}. We calculate weighted means with
$w_i=[\sigma^2(\mu_i)+s_{\rm depth}^2]^{-1}$, with $s_{\rm depth}=0$ for
the LMC and 0.15~mag for the SMC to allow for its depth. The quoted mean
errors, $(\sum_i w_i)^{-1/2}$, exclude common calibration and geometry
uncertainties. Table~\ref{tab:cloud_distance_validation} gives the weighted
means and ordinary standard deviations.

\begin{table}
\tbl{Center-corrected Cloud distance moduli.}{%
\begin{tabular}{llrrr}
\hline
Cloud & Sample & $N$ & $\langle\mu\rangle_w$ & $s_\mu$ \\
 & & & (mag) & (mag) \\
\hline
LMC & O & 425 & $18.463\pm0.005$ & 0.180 \\
LMC & C & 991 & $18.442\pm0.007$ & 0.265 \\
SMC & O & 14 & $18.972\pm0.057$ & 0.187 \\
SMC & C & 72 & $18.920\pm0.032$ & 0.270 \\
\hline
\end{tabular}
}
\label{tab:cloud_distance_validation}
\begin{tabnote}
O and C use all accepted PL and PLC relations, respectively.
$\langle\mu\rangle_w$ is the weighted mean; $s_\mu$ is the ordinary
standard deviation, not the uncertainty on the mean. Weights and
geometry corrections are specified in the text.
\end{tabnote}
\end{table}

For the independent Galactic-center check, we retain the common
$0.50\leq A_G<2.0$~mag amplitude selection and convert the Surot map
reddening to extinction using $A(K_{\rm s})=0.422 E(J-K_{\rm s})$.
The selection in subsection~\ref{subsec:distance_validation} yields
3,355 short-period and 1,508 long-period O-rich Miras. We measure the
distance-modulus mode in each of eight independent $2.5^\circ$ signed-longitude
strips with a Gaussian KDE of bandwidth 0.20~mag.
We fit $\mu_{\rm peak}=\mu_0+a l$ with equal weight per strip, using only
the six strips within $|l|<7.5^\circ$, containing 2,965 and 1,274 stars,
respectively. The outer strips have broader or competing peaks and are
shown only as diagnostics. Varying the strip widths, KDE bandwidths,
longitude range, and functional form of the fits shows estimator
sensitivity; for example, including all $|l|<10^\circ$ changes the
intercepts to 14.60 and 14.44~mag. No alternative consistently improves
the description of both period groups.

\begin{figure}
 \begin{center}
  \includegraphics[width=0.85\columnwidth]{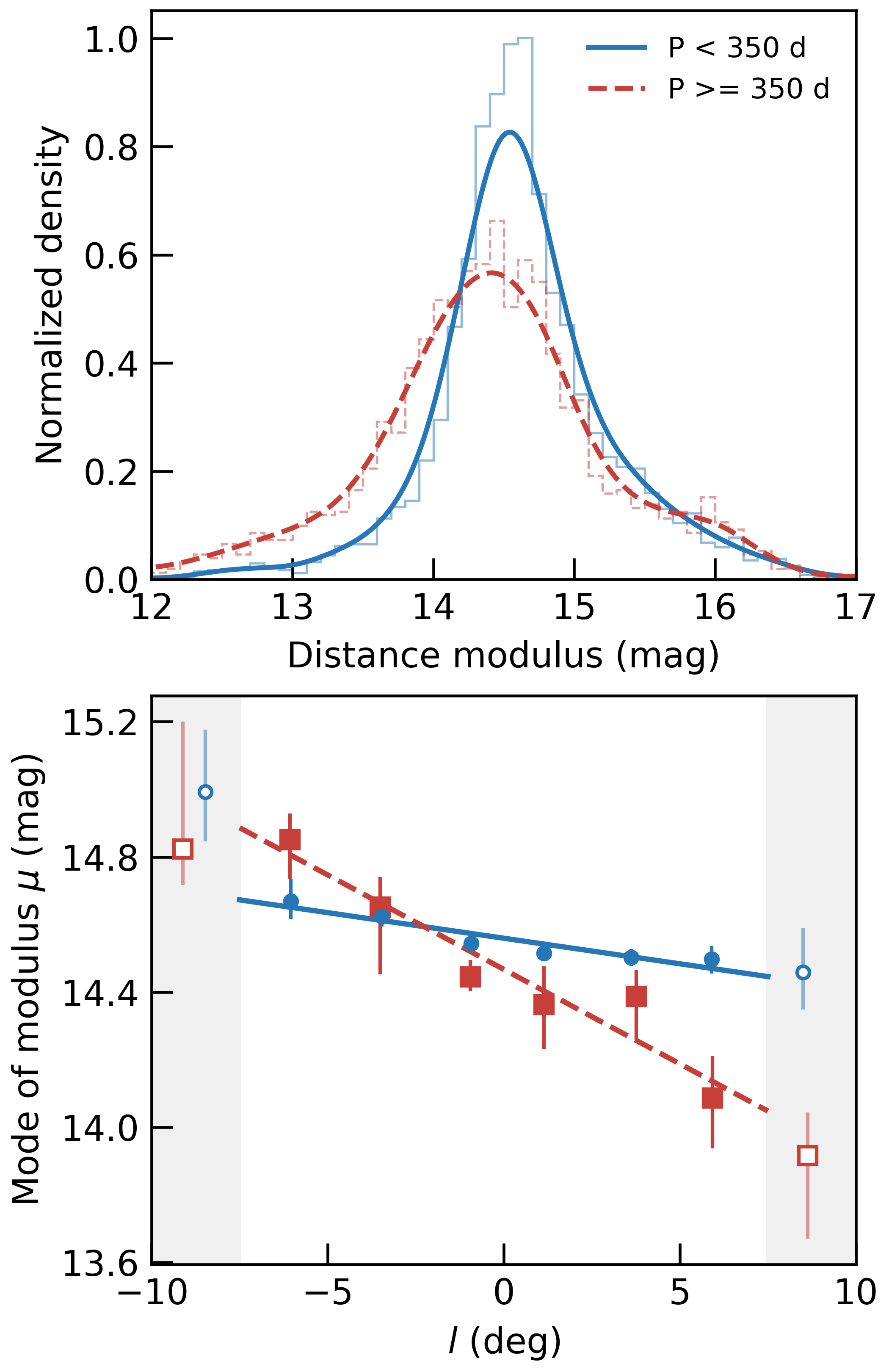}
 \end{center}
\caption{Qualitative O-rich Mira distance-scale check for $|l|<10^\circ$,
$|b|<3^\circ$, Surot-map $A(K_{\rm s})<0.3$~mag, and the common
$0.50\leq A_G<2.0$~mag selection used for this independent check.
The upper panel shows
independently normalized, unsmoothed 0.10-mag distance-modulus histograms
(thin steps) and Gaussian KDEs of bandwidth 0.20~mag (thick curves) for
$P<350$~d (blue solid) and $P\geq350$~d (red dashed), using all valid bands
in both groups. The lower panel shows modes in independent $2.5^\circ$
longitude strips; vertical segments indicate the central 68 percent
bootstrap intervals. Circles and squares denote the short- and long-period
groups, respectively. Lines fit only $|l|<7.5^\circ$; open points in the
shaded outer strips are not fitted.
The intercepts are affected by incompleteness and Galactic structure and
are not precision measurements of $R_0$.
{Alt text: Raw histograms and smoothed curves compare the two period groups
above. Below, strip modes have asymmetric error intervals; central points
determine straight lines, while outer points are shown but not fitted.}}
\label{fig:galactic_centre_distance_validation}
\end{figure}

Figure~\ref{fig:galactic_centre_distance_validation} shows the distributions,
strip modes, and fits for the two period groups.
The strip-mode intervals are the 16th--84th percentiles of 10,000
non-parametric bootstrap realizations at fixed measured moduli. They retain
asymmetry from competing peaks and quantify sampling variation only,
excluding selection, geometry, estimator, and common calibration uncertainties.

\subsection{Released Galactic distance catalog}
\label{app:distance_catalog}

The public catalog contains the 59,527 non-satellite XP-classified O-rich and
Gold C-rich Miras with usable distances in the union of the main
and sensitivity selections (subsection~\ref{subsec:mw_sample}). It provides
distance moduli and formal errors, the photometry used in the fits,
identifiers, and the Gaia Fourier semi-amplitude $A_G$ (column \texttt{AG}).
The flags \texttt{Main} and \texttt{Sens} identify the 56,897 and 59,406
stars in the respective amplitude selections, allowing both samples to be
reconstructed from the public table. Blank WISE entries denote bands not used in the distance fit.
The errors exclude common distance-scale systematics.
\texttt{UseFC}=1 identifies the 31,227 stars satisfying the main disk
selection in subsection~\ref{subsec:mw_spatial_selection}, while
\texttt{UseFCS}=1 identifies the 32,296 stars in the corresponding
common-0.50-mag disk sample. These flags are evaluated before rounding;
a value of 0 does not necessarily indicate non-disk kinematics.

The complete table (\texttt{miras.dat}) and its documentation
(\texttt{ReadMe.txt}) are provided in the supplementary ZIP archive
accompanying the online version of this article. The documentation defines
the columns, reference codes, coordinate conventions, and cross-identification procedures.
Table~\ref{tab:primary_mira_catalog} shows selected columns for the first
ten rows.

\begin{table*}
\caption{Selected columns from the Galactic Mira distance catalog.\label{tab:primary_mira_catalog}}
\begin{center}
\scriptsize
\setlength{\tabcolsep}{3pt}
\begin{tabular}{rclrrccccrll}
\hline
Gaia DR3 source ID & Chem. & C tier & $P$ & $A_G$ & \texttt{Main} & \texttt{Sens} & \texttt{UseFC} & \texttt{UseFCS} & $\mu\pm\sigma(\mu)$ & GCVS & IRAS\\
 & & & (d) & (mag) & & & & & (mag) & & \\
\hline
5940276809386692352 & O & \ldots & 80.49 & 0.644 & 1 & 1 & 1 & 1 & $15.369\pm0.242$ & \ldots & \ldots\\
6012302758068531456 & O & \ldots & 80.75 & 0.510 & 0 & 1 & 0 & 0 & $14.872\pm0.145$ & \ldots & \ldots\\
4017846041738297216 & O & \ldots & 80.89 & 0.609 & 1 & 1 & 0 & 0 & $15.999\pm0.145$ & \ldots & \ldots\\
5967257205480990464 & O & \ldots & 81.09 & 0.648 & 1 & 1 & 0 & 0 & $14.821\pm0.147$ & \ldots & \ldots\\
4068979963899143040 & O & \ldots & 81.14 & 0.552 & 0 & 1 & 0 & 0 & $14.331\pm0.148$ & \ldots & \ldots\\
4077305809506448768 & O & \ldots & 81.24 & 0.713 & 1 & 1 & 0 & 0 & $14.397\pm0.148$ & \ldots & \ldots\\
4104367509428511104 & O & \ldots & 81.61 & 0.587 & 0 & 1 & 0 & 0 & $14.315\pm0.148$ & \ldots & \ldots\\
4121273286633473792 & O & \ldots & 82.37 & 0.778 & 1 & 1 & 0 & 0 & $14.417\pm0.147$ & \ldots & \ldots\\
5871390550496338304 & O & \ldots & 82.65 & 0.696 & 1 & 1 & 1 & 1 & $14.130\pm0.145$ & \ldots & \ldots\\
4049868909920999936 & O & \ldots & 82.97 & 0.981 & 1 & 1 & 0 & 0 & $15.150\pm0.106$ & \ldots & \ldots\\
\hline
\end{tabular}
\end{center}
\noindent\textit{Note.} The first 10 rows are shown; the complete 59,527-row table also contains coordinates and input photometry. $A_G$ is the Gaia DR3 Fourier semi-amplitude. \texttt{Main} and \texttt{Sens} identify the main and common-0.50-mag amplitude selections; \texttt{UseFC} and \texttt{UseFCS} add the corresponding disk selections. Flags use unrounded values. The quoted modulus errors exclude common distance-scale systematics.
\end{table*}

\section{Experimental C-rich Mira period--age comparison}
\label{app:period_age}

The period-age relation of C-rich Miras is less well established
than that of O-rich Miras,
but the expected anti-correlation between period and age is indicated by
limited data sets (Feast, Whitelock, \& Menzies, \yearcite{feast2006};
Zhang \& Sanders, \yearcite{zhang2023}, and references therein).

We construct an explicitly experimental C-rich period--age relation by combining
the spatially resolved Mira period and APOGEE age distributions.
We use the C-rich disk Miras in the public catalog (\texttt{UseFC}=1) and the
catalog ages of APOGEE stars in domains A and B, containing 1,447 and
11,788 reference stars, respectively. 
The following two calculations use the same 1,172 Mira periods
but different APOGEE reference distributions depending on the domain.
We use each full domain, without a low-$\alpha$ restriction, to isolate
how its age distribution sets the provisional period--age scale.
This separate experiment uses nominal catalog values, without resampling
or age and distance perturbations.

\begin{figure}[!t]
 \begin{center}
  \includegraphics[width=0.98\columnwidth]{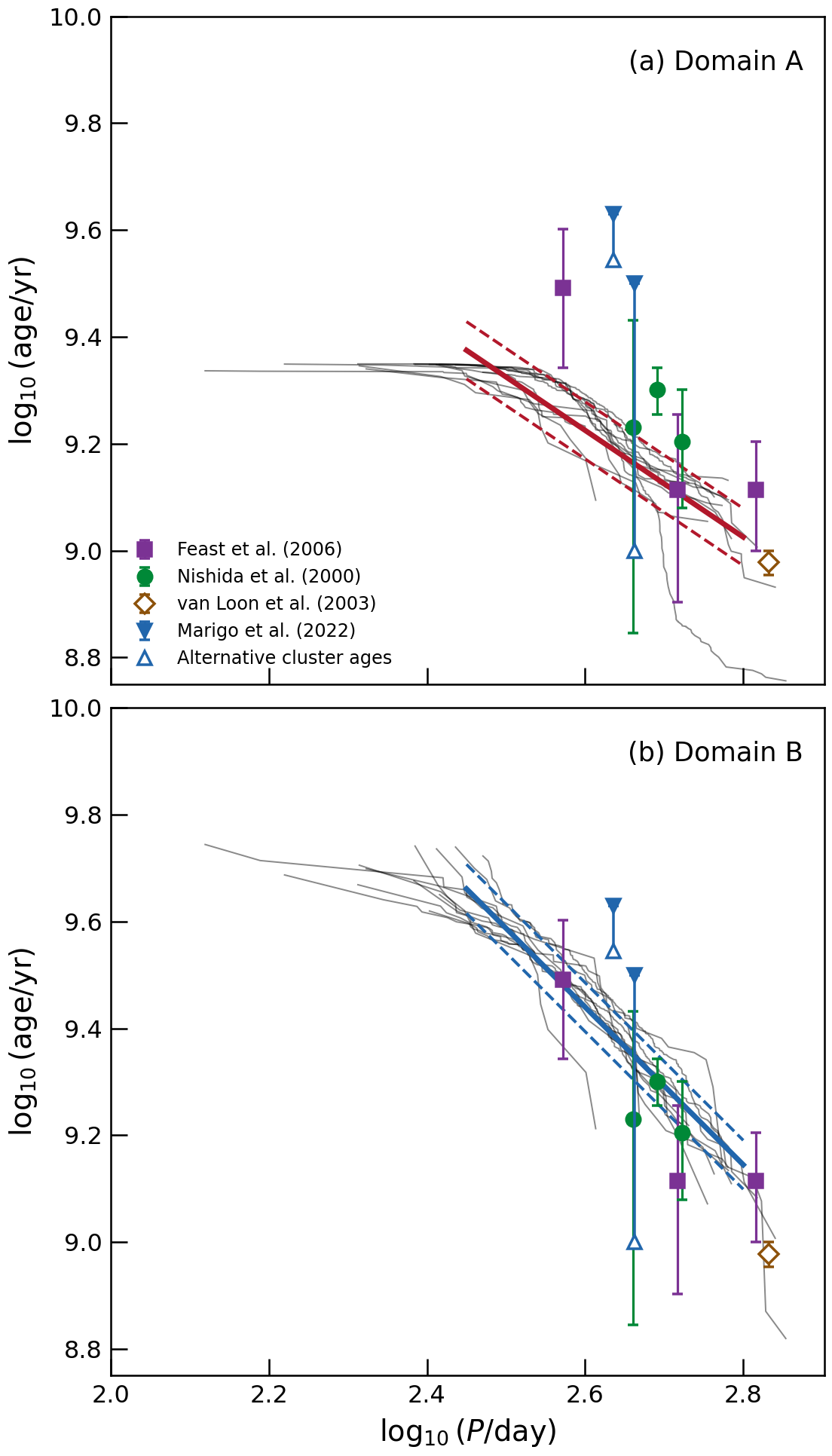}
 \end{center}
\caption{Experimental C-rich Mira period--age relations from all 12 spatial
cells for domain A (upper) and domain B (lower). Thin gray curves are the
independently rank-matched relations from equation
(\ref{eq:cell_period_age_mapping}). The solid colored lines are the
equal-curve straight-line fits in equations
(\ref{eq:experimental_period_age_a}) and
(\ref{eq:experimental_period_age_b}); dashed lines show the corresponding
period-independent RMS envelopes. All fitted lines are restricted to
$2.45<\log_{10}(P/{\rm day})<2.8$. Literature measurements are shown over
100--800~d for comparison but are not used in either fit; these include two
cluster C-rich Mira candidates from \citet{marigo2022} and the approximately 680-d
LI-LMC~1813 in KMHK~1603 from \citet{vanloon2003}. For V493~Mon in Trumpler~5
and [W71b]~030-01 in Pismis~3, filled downward triangles show the adopted cluster ages
of 4.26 and 3.16~Gyr, while open upward triangles show the alternative estimates of
3.5 and 1.0~Gyr discussed by \citet{marigo2022}. A line connects the two
estimates for each star; it is not an error bar, and the endpoints are not
independent calibration objects.
{Alt text: Two vertically stacked panels show twelve decreasing regional
curves and a fitted period--age relation for each of CSP domains A and B,
together with literature measurements. Two linked age estimates are shown
for each of two cluster stars.}}
\label{fig:experimental_period_age}
\end{figure}

First we construct a period--age curve in each spatial cell and fit one
common line for each domain; we then assess the regional age distributions
implied by that line.
To construct a provisional numerical relation, we match ranks
independently in every spatial cell, assigning longer periods to younger
APOGEE age quantiles. For Mira $j$ in cell $i$, we assign
\begin{equation}
 q_{ij}=\frac{{\rm rank}_i(-P_j)-0.5}{N_{{\rm C},i}},
 \qquad t_{ij}^{(D)}=Q_{D,i}(q_{ij}),
 \label{eq:cell_period_age_mapping}
\end{equation}
where $N_{{\rm C},i}$ is the number of C-rich Miras in the cell and
${\rm rank}_i$ gives the ascending rank of its argument, starting at one.
Ranking $-P_j$ therefore places the
longest-period Mira first, assigning it a young age quantile.
Subtracting 0.5 places each rank at the midpoint of its quantile interval,
so $0<q_{ij}<1$. %
The empirical quantile function $Q_{D,i}(q)$ returns the age at cumulative
fraction $q$ in the age distribution of domain-$D$ APOGEE stars in the
same cell. Joining the points $(P_j,t_{ij}^{(D)})$ in period order gives
a monotonic period--age curve for each of the 12 cells in each domain.
The sparsest
cells contain 15 APOGEE stars for domain A and 105 for domain B, so the
domain-A empirical quantiles are more sensitive to sampling. We linearly
interpolate each curve in the $(\log P,\log t)$ plane and sample it uniformly
in logarithmic period over its
observed overlap with $2.45<\log_{10}(P/{\rm day})<2.8$, using 300 equally
spaced points per curve and without extrapolation. We adopt 282--631~d as
the working interval for a straight-line approximation to the main period
range; its endpoints are not physical thresholds or optimized change points. Each curve has the same total weight within its domain, so
cells with more Miras or more densely sampled curves do not dominate. The two
results are
\begin{align}
 \log_{10}(t_{\rm A}/{\rm yr}) &= 11.82
 -1.00\log_{10}(P/{\rm day}),
 \label{eq:experimental_period_age_a}\\
 \log_{10}(t_{\rm B}/{\rm yr}) &= 13.28
 -1.48\log_{10}(P/{\rm day}),
 \label{eq:experimental_period_age_b}
\end{align}
for domains A and B, respectively.
The equal-curve RMS is 0.05~dex for both domains.
The plotted $\pm1$ RMS envelopes are independent of period.
Figure~\ref{fig:experimental_period_age}
shows the two sets of 12 cell relations, their equal-curve linear
approximations, and the adopted RMS intervals.
The two relations differ simply because the adopted CSP domains
select different APOGEE age distributions.
Comparing these distribution-based C-rich period--age mappings with
O-rich calibrations such as that of \citet{zhang2023} suggests that
chemistry-dependent differences may remain despite the similar scale
heights in subsection~\ref{subsec:mw_vertical_structure}. The C-rich
distributions do not establish the same quantitative age at a given
period for both chemistries. This is a tentative indication: the
domain-dependent C-rich mappings are experimental, and the present
comparison does not independently measure the size of a chemistry offset.

\begin{figure*}[!t]
 \begin{center}
  \includegraphics[width=0.98\textwidth]{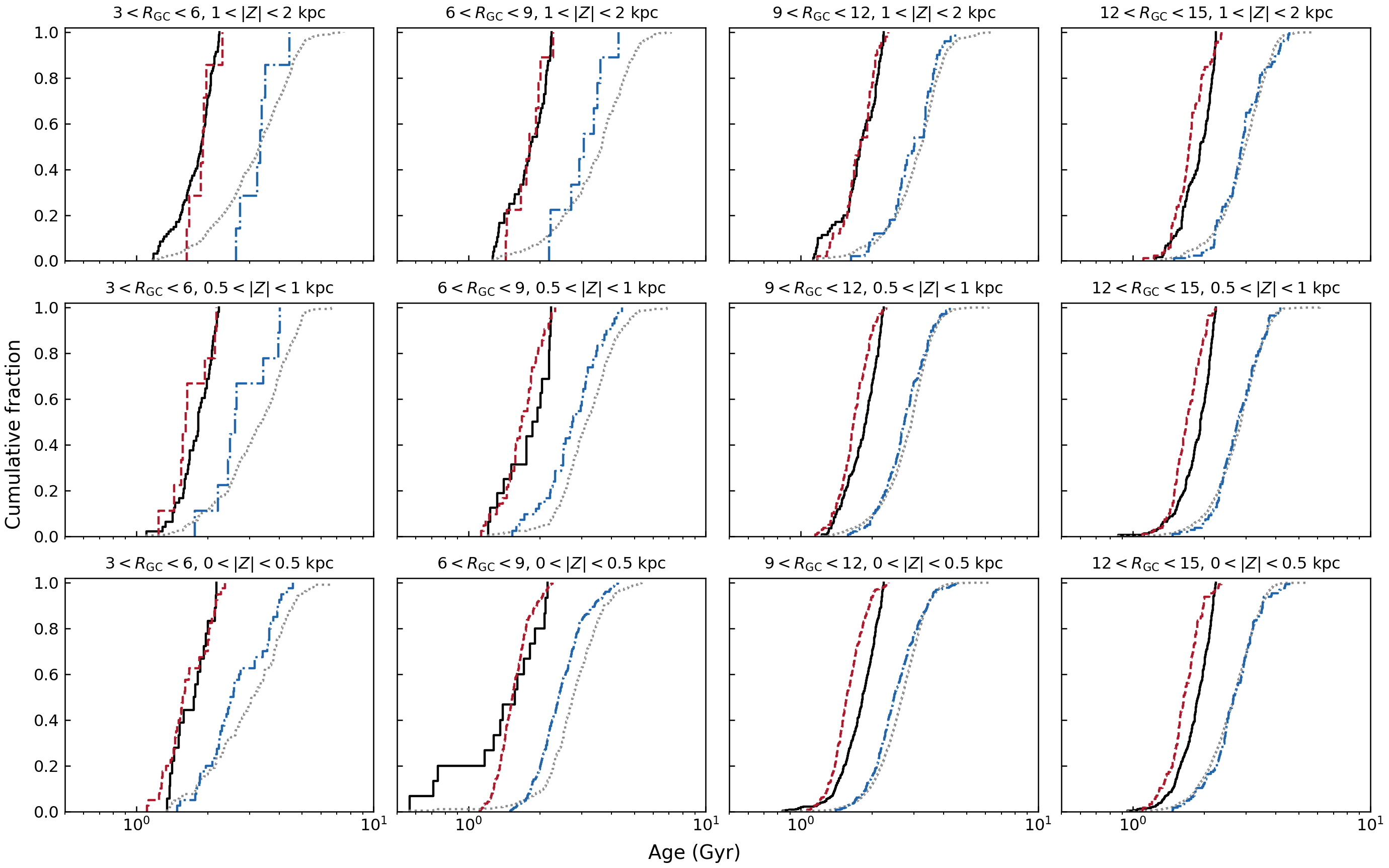}
 \end{center}
\caption{Cumulative APOGEE ages and C-rich Mira ages inferred from the common
linear period--age relations. Black solid and red dashed curves show the APOGEE
domain-A population and Mira ages from equation~(\ref{eq:experimental_period_age_a});
gray dotted and blue dash-dotted curves show the corresponding domain-B populations
and equation~(\ref{eq:experimental_period_age_b}). Each panel identifies its
spatial cell in kpc. Mira periods are restricted to 282--631~d, whereas
each APOGEE curve uses all stars in the corresponding CSP domain.
The age axis is logarithmic and each curve is separately normalized.
Rows run from $1\leq|Z|<2$~kpc at the top to $|Z|<0.5$~kpc at the bottom.
{Alt text: Twelve spatial cells compare two domain-dependent APOGEE age
distributions with Mira ages calculated from the corresponding common
linear relations.}}
\label{fig:age_period_ecdf}
\end{figure*}

Next we apply the common fitted relation for each domain to the Mira periods.
This comparison checks how well a common line represents
the regional distributions used to construct it.
Only the 1,130 Miras within the fitted period interval are used to show
the cumulative age distribution in this comparison;
we do not extrapolate either relation. In each cell we compare the cumulative
distribution of the inferred Mira ages with that of the catalog ages of all
APOGEE stars inside the corresponding domain (figure~\ref{fig:age_period_ecdf}).
Each distribution is normalized by its own number of stars.
The outer-disk curves generally overlap closely for both domains. In several
inner-disk cells the domain-B Mira ages are shifted toward younger values
than the APOGEE distribution, while the sparse domain-A distributions show
larger sampling steps. Thus a common line captures much of the regional
structure but does not reproduce every cumulative distribution. The different
period and age selections also contribute to these discrepancies.

The seven distinct literature constraints within the fitted period range
show a similar trend to the period--age relations derived here.  
\citet{marigo2022} discussed the two cluster C-rich Mira candidates and
considered two different ages for each cluster.
The estimates are 4.3 and 3.2~Gyr for Trumpler 5 and Pismis~3, respectively,
from \citet{CantatGaudin2020}, or 3.5 and 1.0~Gyr for the same clusters
from \citet{dias2021}.
Combining the former ages with other literature points
within the fitted period range
in figure~\ref{fig:experimental_period_age} gives 
unweighted RMS values of 0.24~dex about equation
(\ref{eq:experimental_period_age_a}) and 0.13~dex about equation
(\ref{eq:experimental_period_age_b}), while
using the latter cluster ages leads to 0.19 and 0.16~dex, respectively.  
These results illustrate the uncertainty of this comparison rather than
establishing a preferred domain.
The literature constraints combine kinematic-group and cluster-isochrone estimates
\citep{feast2006,nishida2000,marigo2022} and are not a homogeneous
calibration. The longest-period Feast et al. group and the 680-d van Loon
object are displayed but lie outside the fitted interval.

These relations are experimental: rank matching imposes monotonicity, and
the internal RMS measures the dispersion of constructed regional curves,
not individual Mira age errors or confidence limits. The larger literature
residuals and the difference between domains illustrate limitations that
the internal envelope does not capture. Uncertainty in the domain
boundaries, APOGEE age scale, sparse cell sampling, spatial selection,
evolutionary flux, distances, and chemistry classification is not included.
The relations are therefore testable empirical hypotheses only over
282--631~d and should not be extrapolated or used to calculate an age-resolved
$f_{\rm C}$ without independent period--age relations and residence-time
models for both chemistry classes.

\clearpage
\section{Distance dependence and relative completeness}
\label{app:relative_completeness}

\begin{figure}[!ht]
 \begin{center}
  \includegraphics[width=0.98\columnwidth]{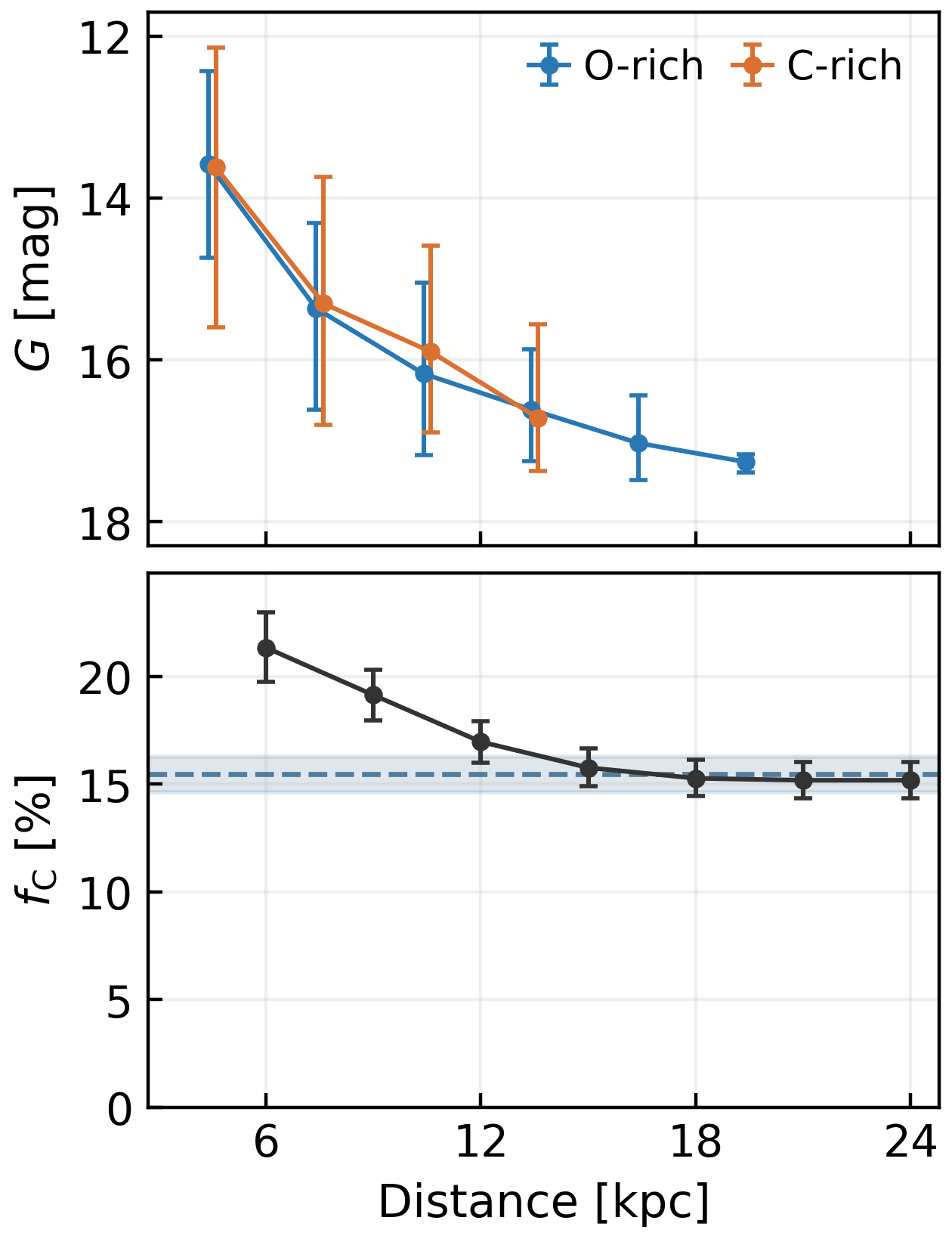}
 \end{center}
\caption{Distance dependence at $9\leq R_{\rm GC}<12$~kpc and $|Z|<0.5$~kpc.
Upper: median $G$ and 16th--84th percentiles of O-rich and C-rich stars in
nominal 3-kpc distance bins.
Lower: median and 16th--84th percentiles of the cumulative
$f_{\rm C}(3<d<D)$ from 10,000 bootstrap-plus-distance-error realizations.
The horizontal coordinate is the bin center above and the upper distance
limit $D$ below. The dashed line and shaded band show the
table~\ref{tab:regional_summary} median and $\pm\sigma_{\rm MC}$.
{Alt text: Two panels show selected Mira G-magnitude distributions and
the cumulative C-rich fraction as a function of heliocentric distance
in the 9--12 kpc annulus.}}
\label{fig:midplane_distance}
\end{figure}

We examine the distance dependence of $f_{\rm C}$ in the four radial annuli
for $|Z|<0.5$~kpc, retaining the main sample's selection criteria.
We exclude $d\leq3$~kpc because nearby bright-source incompleteness is a
separate concern (subsection~\ref{subsec:mw_spatial_selection}).
The cumulative fractions $f_{\rm C}(3<d<D)$ use the 10,000 catalog-bootstrap
and distance-error realizations described in
subsection~\ref{subsec:mw_spatial_results}, with spatial and distance cuts
reapplied and the nominal kinematic veto fixed.
Figure~\ref{fig:midplane_distance} shows the $9\leq R_{\rm GC}<12$~kpc annulus,
which has the largest fractional change.

Here $f_{\rm C}$ decreases from 21.34\% at $D=6$~kpc to 15.18\% at
$D=24$~kpc, a 29\% relative change. The corresponding decreases in the
6--9 and 12--15~kpc annuli are 8\% and 16\%; the innermost annulus remains
near 0.45--0.48\%. These contrasts suggest possible relative underestimates
of order 10--30\%. The $G$ distributions contain 
only selected stars and cannot reveal the missing faint population.
At large distances, both chemistry classes become sparsely sampled, so a
flattening cumulative fraction does not establish completeness.

\end{document}